\documentclass[journal,10pt]{IEEEtran}
\usepackage[T1]{fontenc}
\usepackage{amsmath,amssymb,amsthm,bm,mathtools}
\IfFileExists{newtxtext.sty}{\usepackage{newtxtext,newtxmath}}{\usepackage{mathptmx}}
\usepackage{graphicx,booktabs,array,tabularx}
\usepackage[caption=false,font=footnotesize]{subfig}
\usepackage{placeins}
\usepackage{tikz}
\usetikzlibrary{arrows.meta,positioning,fit,calc}
\usepackage{cite,microtype}
\usepackage[hidelinks]{hyperref}
\allowdisplaybreaks[1]
\newtheorem{theorem}{Theorem}
\newtheorem{proposition}{Proposition}
\newtheorem{lemma}{Lemma}

\theoremstyle{definition}
\theoremstyle{remark}
\newcommand{\ii}{\mathrm{i}}
\newcommand{\dd}{\mathrm{d}}
\newcommand{\Tr}{\operatorname{Tr}}
\newcommand{\Rea}{\operatorname{Re}}
\newcommand{\Ima}{\operatorname{Im}}

\newcommand{\abs}[1]{\lvert#1\rvert}

\newcommand{\vac}{\mathrm{vac}}

\title{Deterministic Preparation of GKP Qudits with Indefinite Causal Order}
\author{%
Seid Koudia\textsuperscript{1,*}, Selssabil Kadid\textsuperscript{2}, Lorenzo M. Procopio \textsuperscript{3},
Symeon Chatzinotas\textsuperscript{1}, and Mérouane Debbah\textsuperscript{4}\\[0.7ex]
{\small\textsuperscript{1}Interdisciplinary Centre for Security, Reliability and Trust (SnT), University of Luxembourg, L-1855 Luxembourg, Luxembourg}\\
{\small\textsuperscript{2}École Nationale Supérieure d'Informatique (ESI), Algiers, Algeria}\\
{\small\textsuperscript{3}Department of Physics and Institute for Photonic Quantum Systems (PhoQS), Paderborn University, Paderborn, Germany}\\
{\small\textsuperscript{4}Digital Future Institute, Khalifa University of Science and Technology, Abu Dhabi, United Arab Emirates}\\[0.3ex]
{\small\textsuperscript{*}Correspondence to Seid Koudia (\href{mailto:seid.koudia@uni.lu}{seid.koudia@uni.lu})}}

\hypersetup{pdfauthor={Seid Koudia, Selssabil Kadid, Lorenzo M. Procopio, Symeon Chatzinotas, Mérouane Debbah}, pdftitle={Deterministic Preparation of Gottesman–Kitaev–Preskill Qudits with Indefinite Causal Order}}

\begin{document}
\maketitle

\begin{abstract}
We develop a deterministic route to finite-energy
Gottesman--Kitaev--Preskill (GKP) qudit states from vacuum through
indefinite causal order. A quantum switch coherently superposes
the two orders of parity and displacement, allowing control
measurement to turn their interference into non-Gaussian filters.
Adaptive readout combines these filters into a localized grid
for every preparation history, without postselection. Deeper
filtering strengthens grid localization and suppresses modular
tails, at a photon cost that we quantify explicitly. Because
this grid quality leaves the encoded logical state dependent
on the history, we introduce a nonlinear bosonic-probe interaction
and measurement-conditioned displacement feedback to target
logical zero. Averaging the probe readout separately for each
source history preserves the grid and tail properties while
providing a logical-fidelity bound, connecting deterministic
grid formation to controlled logical-state preparation.
\end{abstract}


\section{Introduction}
\label{sec:introduction}

\IEEEPARstart{T}{he} Gottesman--Kitaev--Preskill (GKP) construction encodes discrete quantum information in the phase-space lattice of a bosonic mode \cite{gkp, koudia2025crosstalk, koudia2026joint}. Its displacement stabilizers connect the continuous degrees of freedom of an oscillator with the discrete structure of a quantum error-correcting code. This makes GKP states valuable resources for bosonic quantum computation, communication, and sensing. Physical implementations require finite-energy approximations, whose peaks have nonzero width and whose lattice is confined by an envelope. Generating these non-Gaussian states with controlled localization in both quadratures is therefore a central preparation problem.

Several complementary approaches address this problem. Ancilla-assisted phase estimation prepares grid structure by resolving displacement eigenphases \cite{terhal,sensor}, while coherent qubit--oscillator interactions also enable measurement-free deterministic preparation \cite{measurementfree}. Optical approaches include breeding from Schr\"odinger-cat states, with measurement-dependent corrections that can avoid postselection \cite{weigand}. More recent proposals combine Gaussian inputs, parametric amplification, and heralded photon detection to generate non-Gaussian resources for subsequent grid-state synthesis \cite{erkilic2026}. These methods emphasize different combinations of input resources, ancillary control, measurement, and feedforward.

Experimental progress spans trapped-ion motion \cite{fluhmann2019}, superconducting microwave cavities \cite{campagne2020}, and integrated photonics, where squeezed-light circuits and photon-number-resolving detection have enabled heralded optical GKP generation \cite{larsen2025}. The realization of error-corrected GKP qutrits and ququarts further demonstrates the relevance of higher-dimensional bosonic encodings \cite{brockqudits}. This progress motivates preparation guarantees that specify the output lattice, localization, energy, and dependence on the available measurement record.

In parallel, indefinite causal order extends quantum information processing to settings in which the order of operations is itself coherently controlled \cite{oreshkov2012,switch, koudia2019superposition, koudia2023deterministic}. This program extends beyond quantum combs to quantum process matrices. The quantum switch, a particular instance of these quantum process matrices, provides a concrete realization: an auxiliary quantum system correlates two alternative gate orders, and its measurement reveals interference between the corresponding target evolutions. The resulting higher-order process can be causally nonseparable, a property characterized through causal witnesses \cite{witness}. Initially motivated by foundational questions about quantum causal structure, this framework has led to applications in black-box query complexity \cite{query2014}, communication \cite{communication}, and quantum metrology \cite{yin2023}.

Photonic experiments have demonstrated coherent superpositions of gate orders \cite{procopio2015} and verified causal nonseparability through witness measurements \cite{rubino2017}. Photonic metrology experiments have extended the approach to continuous-variable targets \cite{yin2023}. Theoretical studies have also investigated process discrimination \cite{koudia2019superposition}, parameter estimation \cite{procopio2023parameter}, and cavity quantum electrodynamics \cite{procopio}. Recent entanglement-assisted experiments have also tested Bell-like inequalities for device-independent verification of indefinite causal order, with experimental loopholes remaining to be closed \cite{richter2026}. These developments motivate using gate-order interference for bosonic state synthesis. In this setting, conditional sums of Gaussian oscillator evolutions can produce non-Gaussian filters \cite{koudia}. The non-Gaussian resource resides in the joint ancillary control and measurement instrument \cite{gaussian}.

In this paper, we develop a parity--displacement quantum-switch
source and a subsequent ancilla circuit as one preparation pipeline.
The adaptive source retains every control outcome and first certifies
grid squeezing. Its full modular distribution then certifies the
weight outside a fixed correction window. Finally, a finite
record-conditioned circuit uses a coherent bosonic probe, nonlinear
coupling, heterodyne detection, and displacement feedback to target
$|0\rangle_L$. We derive expressions for the logical fidelity, grid moments, and
modular tails for any complete record $(h,z)$ and distinguish those
quantities from the output averaged over the additional probe record.
This distinction is necessary to make the three quality criteria
refer to the same state.

The paper is organised as follows. Section~\ref{sec:model} defines the
GKP lattice, quality criteria, switch, and adaptive source.
Section~\ref{sec:results} proceeds through grid localization,
modular-tail treatment, and logical target setting, concluding with
the guarantees at each level of conditioning. Section~\ref{sec:comparison} discusses
resource costs and literature comparisons. Section~\ref{sec:conclusion}
concludes. Section~\ref{sec:methods} contains the proofs, circuit
compilation, exact evaluation formulas, and complementary extensions.

\section{Model}
\label{sec:model}

\subsection{Square-lattice GKP qudit states}
\label{sec:target}

We use dimensionless quadratures with $[\hat q,\hat p]=\ii$ and vacuum
variance $1/2$. Position and momentum displacements are
\begin{equation*}
T_q(b)=e^{-\ii b\hat p},
\qquad
T_p(b)=e^{\ii b\hat q}.
\end{equation*}
For a square GKP code of dimension $d$, the stabilizer spacing and
logical spacing are
\begin{equation*}
\ell_d=\sqrt{2\pi d},
\qquad
a_d=\frac{2\pi}{\ell_d}
=\sqrt{\frac{2\pi}{d}}.
\end{equation*}
The two displacement stabilizers are
\begin{equation}
U=T_q(\ell_d),
\qquad
V=T_p(\ell_d),
\label{eq:stabilizers}
\end{equation}
which commute because $\ell_d^2=2\pi d$. The logical displacements
$X_d=T_q(a_d)$ and $Z_d=T_p(a_d)$ obey the usual qudit Weyl relation
\cite{gkp,brockqudits}.

For an oscillator state $\rho$, we define
\begin{equation*}
\nu_p=\Tr(\rho U),
\qquad
\nu_q=\Tr(\rho V),
\end{equation*}
and write
\begin{equation*}
C_j=|\nu_j|,
\qquad
\vartheta_j=\arg\nu_j,
\qquad j=q,p.
\end{equation*}
The magnitudes quantify localization with respect to the two GKP
stabilizers, while the phases specify the displacement frame.

The effective variance associated with the stabilizer characteristic is
\begin{equation*}
V_{j,\mathrm{eff}}^{(d)}
=
-\frac{\ln C_j}{\pi d}.
\end{equation*}
To compare different logical dimensions at the same width relative to
the logical spacing, we use
\begin{equation}
s_{j,\mathrm{rel}}
=
-10\log_{10}
\left(
\frac{-\ln C_j}{\pi}
\right).
\label{eq:relative}
\end{equation}
For $d=2$, this reduces to the squeezing convention used for the qubit
case.

\subsection{Parity--displacement quantum switch}
\label{sec:switchmodel}

Let
\begin{equation*}
P=e^{\ii\pi\hat a^\dagger\hat a}
\end{equation*}
denote parity. Since
\begin{equation*}
PT_j(b)=T_j(-b)P,
\end{equation*}
the parity--displacement quantum switch is
\begin{equation}
\mathbb W_j(b)
=
|0\rangle\!\langle0|_C\otimes T_j(b)P
+
|1\rangle\!\langle1|_C\otimes PT_j(b).
\label{eq:switch}
\end{equation}
The two control components therefore apply parity and displacement in
opposite orders.

The control is prepared in $|+\rangle_C$ and measured in the
equatorial basis
\begin{equation*}
|s_\varphi\rangle_C
=
\frac{|0\rangle+s e^{\ii\varphi}|1\rangle}{\sqrt2},
\qquad
s\in\{+1,-1\}.
\end{equation*}
Conditioned on the measured value $s$, the oscillator undergoes
\begin{equation}
K_{s,\varphi}^{(j)}(b)
=
\frac{
T_j(b)+s e^{-\ii\varphi}T_j(-b)
}{2}P .
\label{eq:K}
\end{equation}
Both outcomes are retained and form a complete instrument,
\begin{equation*}
\sum_s
K_{s,\varphi}^{(j)\dagger}(b)
K_{s,\varphi}^{(j)}(b)
=
I.
\end{equation*}

For the known parity and displacement gates, Eq.~\eqref{eq:switch}
also has the exact form
\begin{align}
\mathbb W_j(b)
&=
\mathrm{CD}_j(b)(I_C\otimes P),
\label{eq:cd}\\
\mathrm{CD}_j(b)
&=
|0\rangle\!\langle0|\otimes T_j(b)
+
|1\rangle\!\langle1|\otimes T_j(-b).
\nonumber
\end{align}

For the preparation protocol, a parity operation before the switch
and an unconditional displacement $T_j(b)$ after its readout give
\begin{equation}
T_j(b)K_{s,\varphi}^{(j)}(b)P
=
s e^{-\ii\varphi}
M_{s,\varphi}\!\left[T_j(2b)\right],
\label{eq:switch_to_phasefactor}
\end{equation}
where
\begin{equation}
M_{s,\varphi}(W)
=
\frac{I+s e^{\ii\varphi}W}{2}.
\label{eq:phasefactor}
\end{equation}
The prefactor in Eq.~\eqref{eq:switch_to_phasefactor} is a global phase.
The derivation of Eqs.~\eqref{eq:cd} and
\eqref{eq:switch_to_phasefactor} is given in
Section~\ref{sec:methods_compile}.

\subsection{Adaptive quantum switch grid preparation}
\label{sec:protocol}

\begin{figure*}[p]
\centering
\subfloat[Adaptive sequence for $r=3$, six switch calls and $64$
retained histories.\label{fig:protocol_sequence}]{%
\includegraphics[width=\textwidth]{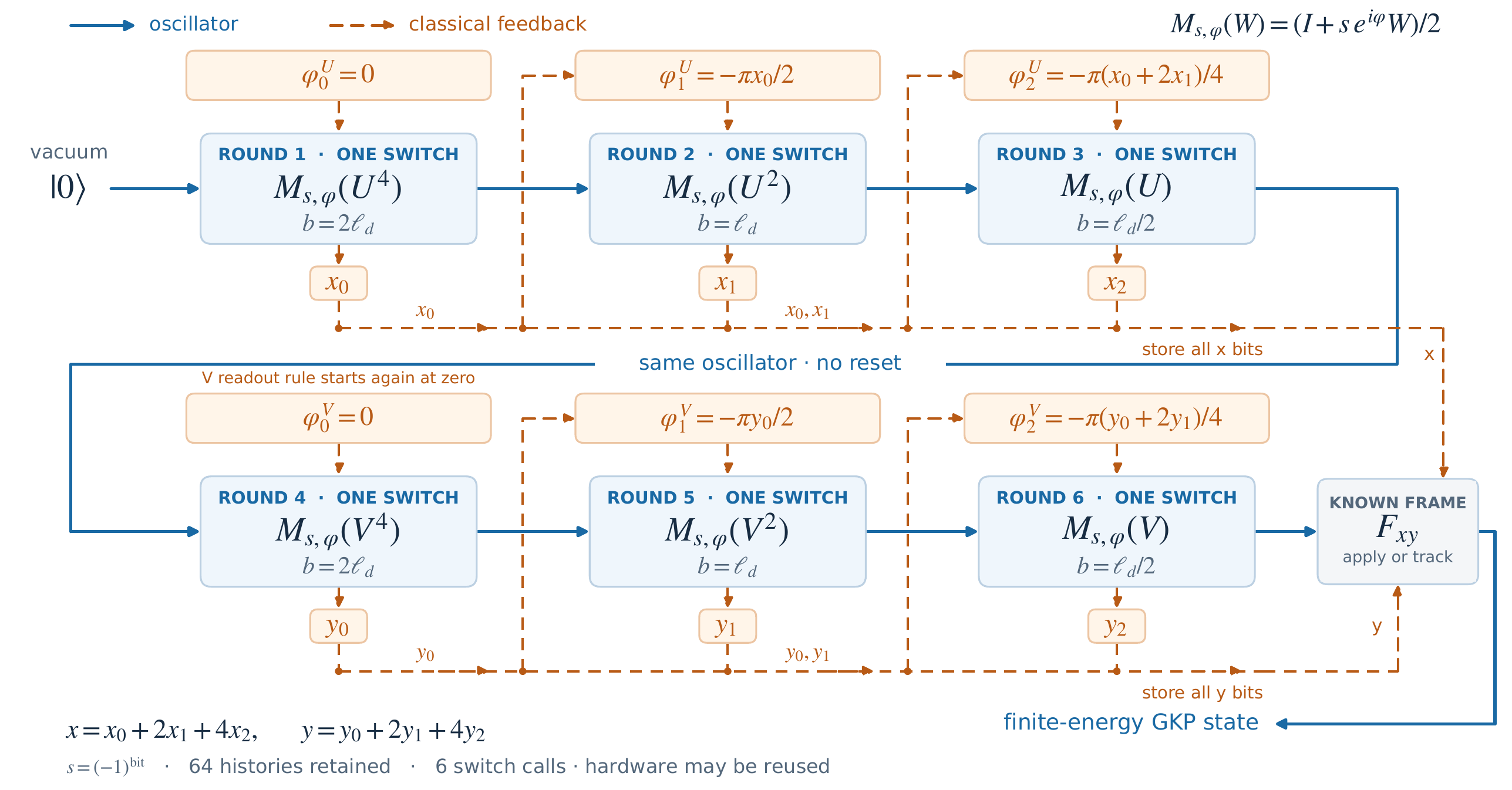}}

\vspace{1.0ex}
\subfloat[One corrected parity--displacement
quantum-switch round.\label{fig:protocol_switch}]{%
\includegraphics[width=\textwidth]{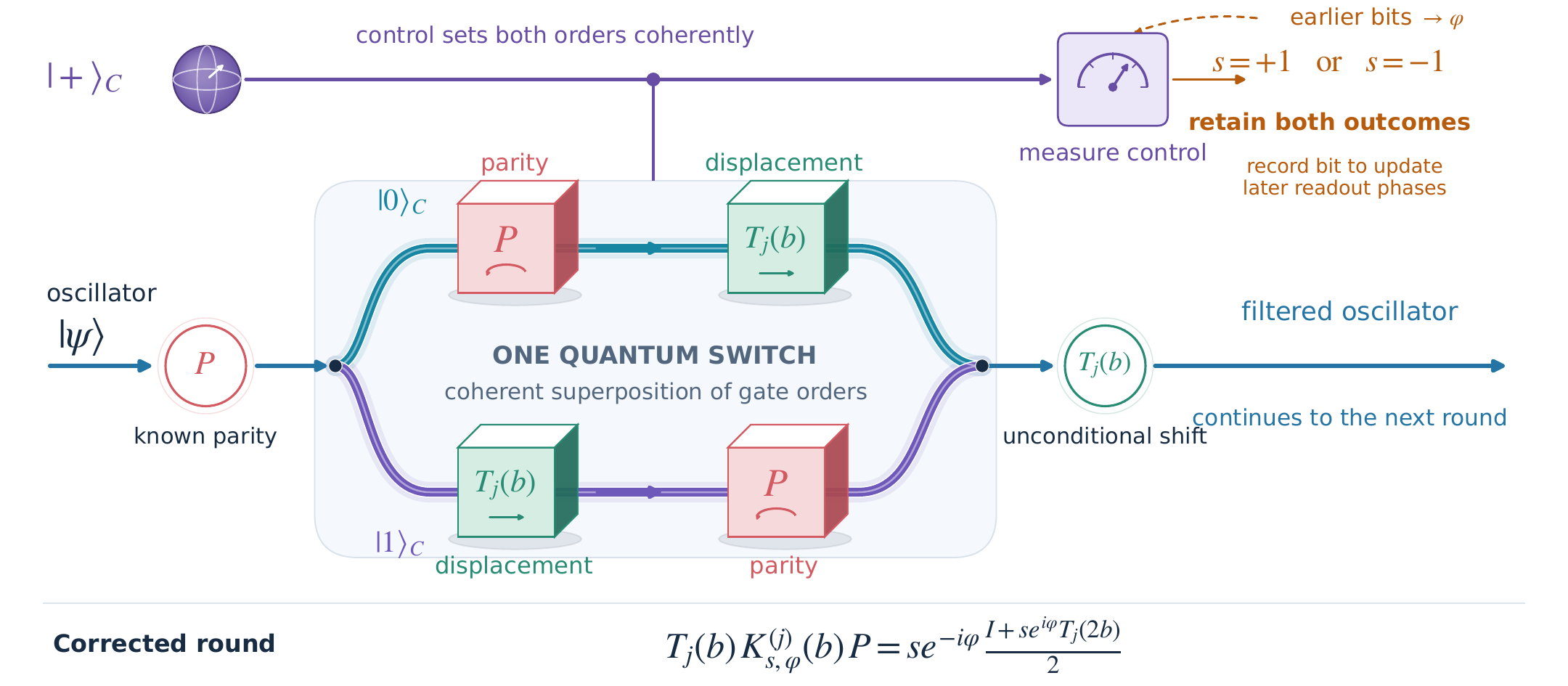}}
\caption{Adaptive quantum-switch preparation from vacuum.
The same bosonic mode passes through the $U^4,U^2,U$ and $V^4,V^2,V$ blocks.
Each round prepares or resets the control, uses one switch, measures only
the control, and retains either sign. Dashed amber paths carry classical
feedback. The ribbons in (b) show the two control-conditioned gate orders.
The parity before the switch and the unconditional displacement after readout
give the filter in Eq.~\eqref{eq:switch_to_phasefactor}.
The final known frame is applied or tracked classically.}
\label{fig:protocol}
\end{figure*}

Figure~\ref{fig:protocol_sequence} shows the
complete adaptive sequence, and Fig.~\ref{fig:protocol_switch} shows
one corrected quantum-switch round. The same bosonic mode is retained throughout. At each round,
the control qubit is prepared, one quantum-switch factor
\eqref{eq:switch_to_phasefactor} is applied, and the control is
measured. The measured bit determines the analysis phase of the next
round. No measurement history is rejected.

The protocol estimates the phases of the two commuting GKP
stabilizers $U$ and $V$ defined in Eq.~\eqref{eq:stabilizers}. Let
$m=2^r$. For either stabilizer $W\in\{U,V\}$, the $r$ rounds use
\begin{equation*}
W_t
=
W^{2^{r-1-t}},
\qquad
t=0,\ldots,r-1.
\end{equation*}
Using Eq.~\eqref{eq:switch_to_phasefactor}, the corresponding
translation in the $t$th quantum switch is
\begin{equation*}
b_t
=
\frac{\ell_d}{2}2^{r-1-t}.
\end{equation*}

Let $x_t\in\{0,1\}$ denote the measured bit and
$s_t=(-1)^{x_t}$. The previously obtained bits define
\begin{equation*}
\beta_t
=
\sum_{u<t}2^u x_u ,
\end{equation*}
and the next control is measured with phase
\begin{equation}
\varphi_t
=
-\frac{2\pi\beta_t}{2^{t+1}}.
\label{eq:settings}
\end{equation}
The same rule is applied independently to the
second stabilizer.

For the six-switch protocol ($r=3$), the three rounds for one
stabilizer implement
\begin{equation*}
W^4\rightarrow W^2\rightarrow W .
\end{equation*}
The full two-axis sequence is therefore
\begin{equation*}
U^4\rightarrow U^2\rightarrow U
\rightarrow
V^4\rightarrow V^2\rightarrow V
\end{equation*}
and uses six quantum-switch calls.

For the first stabilizer, the $r$ measured bits define
\begin{equation*}
x=\sum_{t=0}^{r-1}2^t x_t,
\qquad
\theta_x=\frac{2\pi x}{m}.
\end{equation*}
The product of the $r$ factors in Eq.~\eqref{eq:phasefactor} is
\begin{equation}
A_x(U)
=
\prod_{t=0}^{r-1}
M_{s_t,\varphi_t}
\!\left(U^{2^{r-1-t}}\right)
=
\frac{1}{m}
\sum_{k=0}^{m-1}
e^{-\ii k\theta_x}U^k .
\label{eq:Ax}
\end{equation}
The second stabilizer gives, in the same way,
\begin{equation}
A_y(V)
=
\frac{1}{m}
\sum_{k=0}^{m-1}
e^{-\ii k\theta_y}V^k .
\label{eq:Ay}
\end{equation}

For $r=3$, the complete measurement record is
\begin{equation*}
(x,y)\in\{0,\ldots,7\}^2,
\end{equation*}
giving $64$ possible histories. Every history is retained. It
determines the conditional oscillator state and its stabilizer frame.
The corresponding output states, history probabilities, and
deterministic preparation guarantee are stated in
Section~\ref{sec:results}.

\section{Results}
\label{sec:results}

We follow the output of the adaptive source from grid formation to
logical target preparation. First we establish a squeezing guarantee
for every measurement history and examine its resource cost. We then
test the probability outside a modular correction window, before
adding a bosonic probe that targets a specified logical state. This
order separates three properties of the same mode: grid localization,
correction-window quality, and encoded logical content. Proofs and
evaluation formulas are collected in Section~\ref{sec:methods}.

\subsection{Deterministic grid preparation}
\label{sec:result_states}

The two stabilizer blocks produce a record $h=(x,y)$, where
$x,y\in\{0,\ldots,m-1\}$ and $m=2^r$. The Fourier filters in
Eqs.~\eqref{eq:Ax} and~\eqref{eq:Ay} give the conditional state
\begin{equation}
|\widetilde\psi_{xy}^{(d)}\rangle
=A_x(U)A_y(V)|\mathrm{vac}\rangle,
\qquad
p_{xy}=\langle\widetilde\psi_{xy}^{(d)}|\widetilde\psi_{xy}^{(d)}\rangle .
\label{eq:result_output}
\end{equation}
Equivalently,
\begin{equation}
|\widetilde\psi_{xy}^{(d)}\rangle
=\frac{1}{m^2}\sum_{n,k=0}^{m-1}
(-1)^{dnk}e^{-\ii(n\theta_x+k\theta_y)}
\left|\frac{\ell_d(n+\ii k)}{\sqrt2}\right\rangle .
\label{eq:result_coherent_output}
\end{equation}
The normalized state is
$|\psi_{xy}^{(d)}\rangle=p_{xy}^{-1/2}|\widetilde\psi_{xy}^{(d)}\rangle$.

The record changes the phases of a finite superposition of displaced
vacuum states. Every output therefore has finite energy, but this
alone does not establish a useful grid. The following theorem bounds
the least localized output and turns instrument completeness into a
deterministic quality guarantee.

\begin{theorem}[Uniform finite-energy grid localization]
\label{thm:allrecords}

Fix an integer square-GKP dimension $d\ge2$ and define
\begin{equation}
\begin{aligned}
\epsilon_d
&=2\sum_{n=1}^{\infty}e^{-\pi d n^2/2},\\
\delta_d
&=(1+\epsilon_d)^2-1,\\
R_d
&=
\begin{cases}
\dfrac{1+\epsilon_d}{1-\epsilon_d},
& d \text{ even},\\[2mm]
\dfrac{1+\delta_d}{1-\delta_d},
& d \text{ odd}.
\end{cases}
\end{aligned}
\label{eq:R_d}
\end{equation}
Choose $m=2^r>R_d$.
For vacuum input and the ideal operations and adaptive phases specified in Section~\ref{sec:protocol}, every record $(x,y)$ has nonzero probability and finite energy. Its two stabilizer magnitudes satisfy
\begin{equation}
C_j(x,y)\ge1-\frac{R_d}{m},
\qquad j=q,p,
\label{eq:Cbound_result}
\end{equation}
and hence
\begin{equation}
s_{j,\mathrm{rel}}(x,y)
\ge
-10\log_{10}\!\left[
\frac{-\ln(1-R_d/m)}{\pi}
\right]
\equiv s_{\mathrm{cert}}(d,m).
\label{eq:sbound_result}
\end{equation}
The complete instrument has $\sum_{x,y}p_{xy}=1$.
Thus every run succeeds at the declared localization criterion.
\end{theorem}

At the six-switch operating point, $r=3$ gives $64$ histories and
more than $12.9$~dB relative squeezing in both quadratures for every
integer $d\ge2$. The bound covers each history, including rare ones.
Methods also gives a sufficient depth for any chosen squeezing target.

The adaptive readout determines localization. A final displacement
aligns the remaining stabilizer phases. Writing
$\nu_p=C_pe^{\ii\vartheta_p}$ and
$\nu_q=C_qe^{\ii\vartheta_q}$, the correction
\begin{equation}
F_{xy}^{\mathrm{phase}}
=T_q(-\vartheta_q/\ell_d)
 T_p(\vartheta_p/\ell_d)
\label{eq:frame_result}
\end{equation}
sets both phases to zero without changing their magnitudes. It can
be applied to the mode or retained as a classical frame update.
Alignment makes the grids comparable, while their logical states can
still differ. A pure bosonic output can have a mixed decoded logical
state through correlations with its syndrome. Section~\ref{sec:logical_target_stage}
examines how to prepare a prescribed logical state.

\subsection{Grid quality and resource scaling}
\label{sec:result_scaling}

\begin{figure*}[t]
\centering
\includegraphics[width=.48\textwidth]{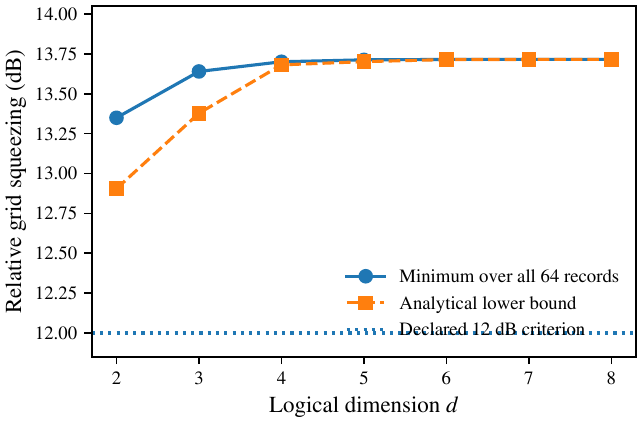}\hfill
\includegraphics[width=.48\textwidth]{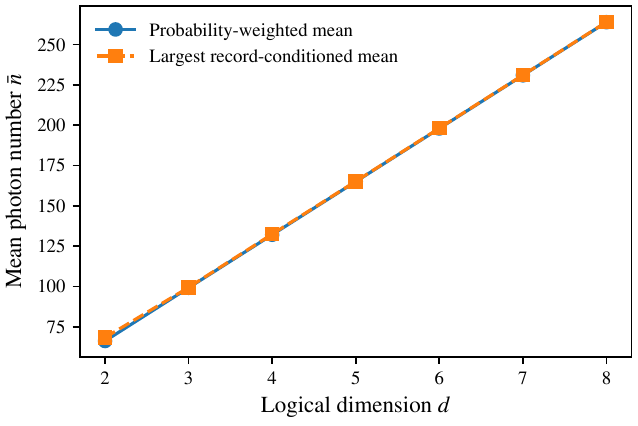}
\caption{Six-switch results versus qudit dimension. Left: minimum relative squeezing over both quadratures and all 64 histories, together with the analytical bound and the 12~dB reference level. Right: probability-weighted mean photon number and largest conditional photon number. Every history is retained.}
\label{fig:dimension}
\end{figure*}

Exact finite sums give the probability, stabilizer moments, and energy
of every history, without sampling records or imposing an oscillator
cutoff. Table~\ref{tab:main} and Fig.~\ref{fig:dimension} compare the
complete six-switch outputs across qudit dimensions. The calculated
minimum squeezing exceeds the analytical bound. Increasing the
dimension improves localization only modestly, whereas the larger
lattice spacing raises the photon cost.

\begin{table*}[t]\centering
\caption{Grid squeezing, record probabilities, and photon numbers for six-switch preparation from vacuum. The minima include both quadratures and every history. The final column gives the largest conditional mean photon number.}
\label{tab:main}
\begin{tabular}{@{}rrrrrr@{}}\toprule
$d$ & Certified minimum (dB) & Calculated minimum (dB) & Record probability (\%) & Mean photons & Largest mean\\\midrule
2 & 12.90 & 13.35 & 1.34--1.81 & 66.2 & 68.3\\
3 & 13.37 & 13.64 & 1.51--1.61 & 99.2 & 99.4\\
4 & 13.68 & 13.70 & 1.55--1.57 & 132.1 & 132.5\\
5 & 13.70 & 13.71 & $\simeq1.56$ & 165.0 & 165.2\\
6 & 13.71 & 13.72 & $\simeq1.56$ & 198.0 & 198.2\\
7 & 13.71 & 13.72 & $\simeq1.56$ & 231.0 & 231.1\\
8 & 13.71 & 13.72 & $\simeq1.56$ & 264.0 & 264.1\\
\bottomrule\end{tabular}
\end{table*}

\begin{figure*}[t]
\centering
\includegraphics[width=.48\textwidth]{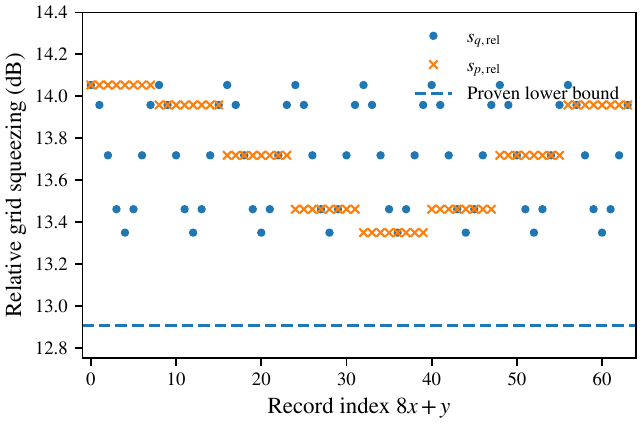}\hfill
\includegraphics[width=.48\textwidth]{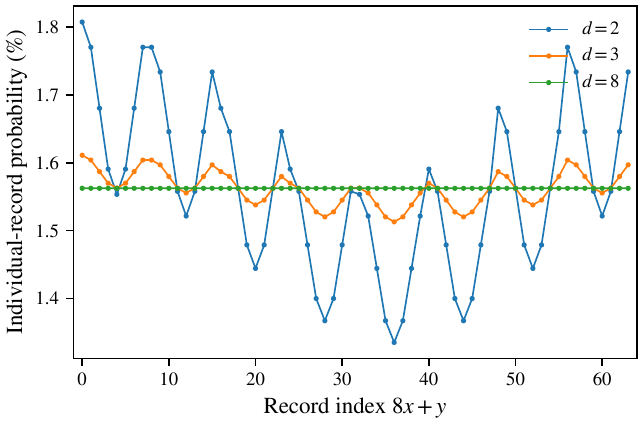}
\caption{Complete six-switch record set. Left: the two squeezing values for every qubit history. Right: the 64 record probabilities for $d=2,3,8$. }
\label{fig:allhistories}
\end{figure*}

The record-level comparison in Fig.~\ref{fig:allhistories} shows how
this uniform guarantee coexists with unequal outcome probabilities.
Those probabilities become more uniform as the dimension increases. Every
record remains part of the prepared ensemble.

\begin{figure}[t]
\centering
\includegraphics[width=\columnwidth]{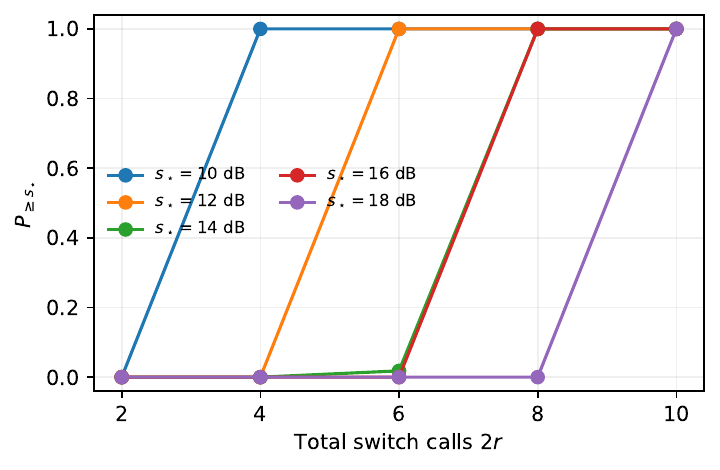}
\caption{Threshold-resolved preparation probability for the qubit. The curves show Eq.~\eqref{eq:threshold_probability} as the switch depth increases. Six calls place the complete probability mass above 12~dB.}
\label{fig:threshold_success}
\end{figure}

\begin{figure*}[t]
\centering
\includegraphics[width=.48\textwidth]{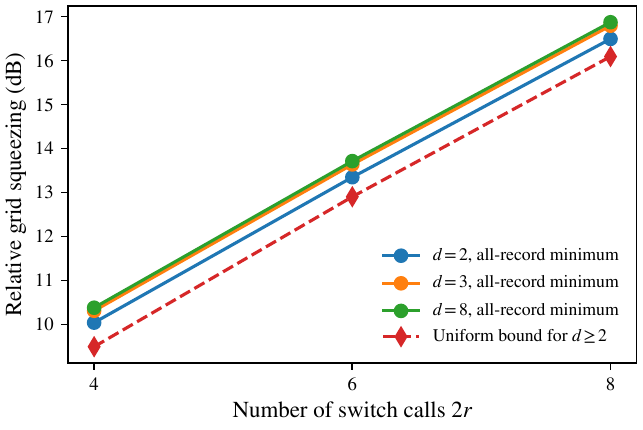}\hfill
\includegraphics[width=.48\textwidth]{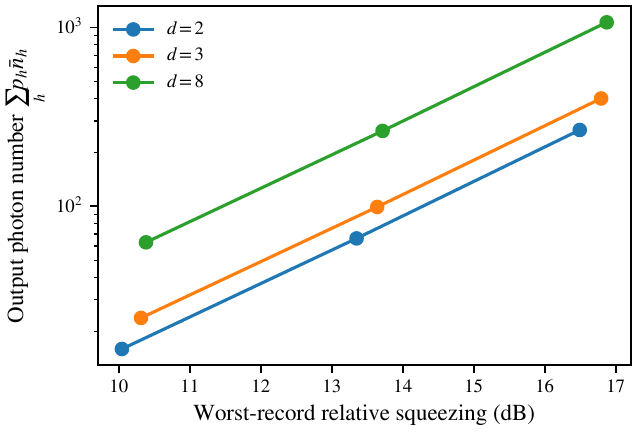}
\caption{Depth and resource tradeoff. Left: minimum squeezing over all histories for four, six, and eight switch calls. Right: probability-weighted mean energy versus the worst-history squeezing. All outcomes are retained at every depth.}
\label{fig:depth}
\end{figure*}

Depth provides a second way to improve the grid. For a declared
squeezing threshold $s_*$, define
\begin{equation}
P_{\ge s_*}^{(d,r)}
=\sum_{x,y}p_{xy}\,
\mathbf 1\!\left[
\min\{s_{q,\mathrm{rel}},s_{p,\mathrm{rel}}\}
\ge s_*
\right].
\label{eq:threshold_probability}
\end{equation}
Figure~\ref{fig:threshold_success} shows the transition to unit
probability when the least localized history crosses the threshold.
The corresponding energy increase in Table~\ref{tab:depth} and
Fig.~\ref{fig:depth} makes clear that a stronger uniform guarantee
requires a wider displacement range.

\begin{table*}[t]\centering
\caption{Effect of switch depth on grid squeezing and photon number. Minimum relative squeezing is reported in dB over both quadratures and all histories. Mean photon numbers are weighted by the history probabilities.}\label{tab:depth}
\begin{tabular}{@{}rrrrrrr@{}}\toprule
Switch calls $2r$ & Histories & $s_{\min}(2,r)$ & $s_{\min}(3,r)$ & $s_{\min}(8,r)$ & $\bar n_{\mathrm{avg}}$, $d=2$ & $\bar n_{\mathrm{avg}}$, $d=8$\\\midrule
4 & 16 & 10.04 & 10.31 & 10.38 & 15.94 & 62.91 \\
6 & 64 & 13.35 & 13.64 & 13.72 & 66.16 & 263.96 \\
8 & 256 & 16.49 & 16.79 & 16.87 & 267.21 & 1068.21 \\
\bottomrule\end{tabular}
\end{table*}

\begin{figure*}[t]
\centering
\includegraphics[width=.47\textwidth]{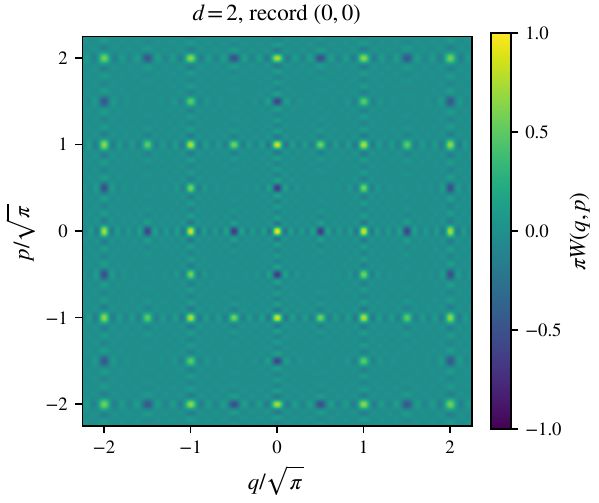}\hfill
\includegraphics[width=.47\textwidth]{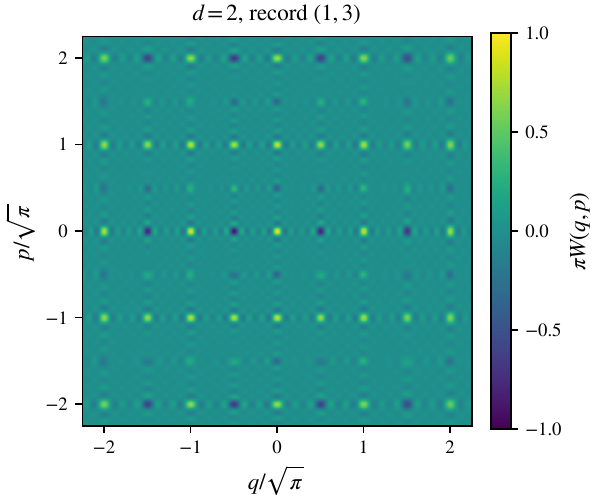}\\[2mm]
\includegraphics[width=.47\textwidth]{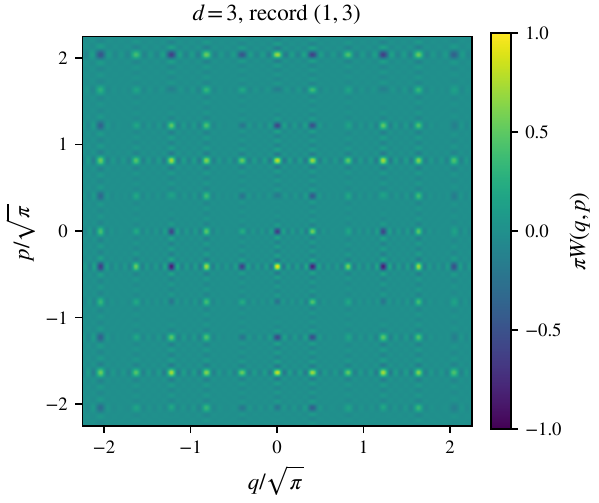}\hfill
\includegraphics[width=.47\textwidth]{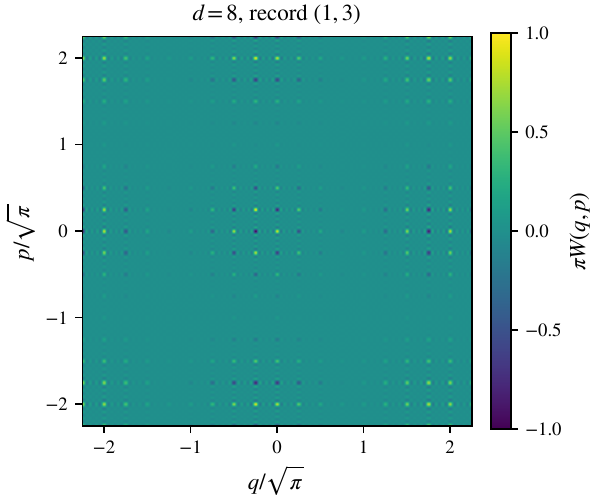}
\caption{Wigner functions of conditional six-switch outputs after the history-dependent displacement correction. Top: two qubit histories. Bottom: the same nonzero history label for $d=3$ and $d=8$.}
\label{fig:wigner_records}
\end{figure*}

The Wigner panels in Fig.~\ref{fig:wigner_records} resolve what the
squeezing statistic leaves unspecified. Different records produce
different interference patterns and envelopes, even after frame
alignment.

\subsection{Modular tails and photon cost}
\label{sec:tail_bounds}

A large stabilizer moment can coexist with appreciable weight in the
modular sidelobes. We therefore test the full distribution against a
correction window, requiring the probability outside it to be below
$1\%$ for every retained history. This adds a quality condition that
the squeezing plots alone cannot certify.

Let $h=(x,y)$, with $x,y\in\{0,\ldots,m-1\}$, and let $(\theta,\eta)$
be the joint spectral phases of the commuting stabilizers $(U,V)$.
Write $\operatorname{wrap}(t)\in(-\pi,\pi]$ for reduction modulo $2\pi$.
For the reference phase $\theta_x=2\pi x/m$ and $\theta_y=2\pi y/m$,
define
\begin{align}
 E_p^{(\alpha)}(h)&=\Pr_h\{\abs{\operatorname{wrap}(\theta-\theta_x)}>\alpha\},
 \label{eq:tail_Ep}\\
 E_q^{(\alpha)}(h)&=\Pr_h\{\abs{\operatorname{wrap}(\eta-\theta_y)}>\alpha\}.
 \label{eq:tail_Eq}
\end{align}
Here $\Pr_h$ is the normalized conditional spectral measure of the
actual finite-energy state in Eq.~\eqref{eq:result_output}. The displacement
\begin{equation}
 F_h^{\mathrm{bin}}=
 T_q(-\theta_y/\ell_d)T_p(\theta_x/\ell_d)
 \label{eq:tail_binframe}
\end{equation}
places both reference phase centers at zero. Consequently, Eqs.~\eqref{eq:tail_Ep}
and~\eqref{eq:tail_Eq} are the zero-centered modular tails of the
corrected state. The correction can also be recorded as a known frame.

Throughout this section, $E_j(h)=E_j^{(\pi/3)}(h)$. Since
$U=e^{-\ii\ell_d\hat p}$ and $V=e^{\ii\ell_d\hat q}$, the corresponding
window after the frame update is
\begin{equation*}
 \abs{p_{\mathrm{mod}}},\ \abs{q_{\mathrm{mod}}}
 \le\frac{\pi}{3\ell_d}=\frac{a_d}{6}.
\end{equation*}
Each modular coordinate is reduced to one cell of width $a_d$.
For the qubit this half-width is $\sqrt\pi/6$. In every dimension it
occupies the same fraction of the logical spacing. The window leaves
a geometric reserve for error correction: if both modular coordinates
lie within $a_d/6$, an additional displacement smaller than $a_d/3$
in each component keeps them inside the nearest-cell region
$(-a_d/2,a_d/2)$. The joint tail bounds the weight outside this
sufficient condition. It is an intrinsic state statistic, not the
failure probability of a specified noisy recovery channel.

The reference phase correction in Eq.~\eqref{eq:tail_binframe} and the
moment-phase correction in Eq.~\eqref{eq:frame_result} are
distinct. The reference phase need not equal the argument of the first
stabilizer moment. The theorem below uses the reference-phase convention explicitly.
Geometric centering of the envelope is compatible with it, provided the
known centering phases are included in the subsequent frame update. The convention is specified in Methods. The next theorem controls the filter sidelobes uniformly over source
histories. It strengthens the grid certificate to the stated
correction-window requirement.

\begin{theorem}[Marginal-tail preparation]
\label{thm:one_percent_tails}
For vacuum input and every integer $d\ge2$, apply the adaptive dyadic
instrument with $r=6$ rounds per stabilizer, $m=64$, and the reference phase of Eq.~\eqref{eq:tail_binframe}. Every one of its $m^2$
histories has nonzero probability, finite output energy, and
\begin{equation*}
 E_p(h),\ E_q(h)<0.95\%<1\%.
\end{equation*}
The complete schedule uses twelve switch calls:
\begin{equation}
 \underbrace{U^{32},U^{16},U^8,U^4,U^2,U}_{6\ \mathrm{rounds}},
 \quad
 \underbrace{V^{32},V^{16},V^8,V^4,V^2,V}_{6\ \mathrm{rounds}}.
 \label{eq:tail_12call_schedule}
\end{equation}
Every history satisfies the two-marginal criterion.
\end{theorem}

This deeper source uses the same switch primitive and adaptive phase
rule as the six-call circuit in Fig.~\ref{fig:protocol_sequence}. Only
the dyadic schedule in Eq.~\eqref{eq:tail_12call_schedule} changes.
Methods treats the full Fourier profile, including its sidelobes,
and certifies the constants separately for even and odd dimensions.

It is also useful to distinguish a joint outside-window event. The
commuting stabilizers define a joint modular spectral measure, even
though the unwrapped quadratures do not commute. Set
\begin{equation*}
 E_{\cup}(h)=\Pr_h\{\abs{\operatorname{wrap}(\theta-\theta_x)}>\pi/3
 \ \mathrm{or}\
 \abs{\operatorname{wrap}(\eta-\theta_y)}>\pi/3\}.
\end{equation*}

A further round in each stabilizer block is sufficient for this
stronger requirement. With $r=7$, $m=128$, and the same frame convention,
every history has
\begin{align}
 E_p(h),\ E_q(h)&<0.485\%,
\notag
\\
 E_{\cup}(h)&\le E_p(h)+E_q(h)
 <0.97\%.\label{eq:tail_14call_union}
\end{align}
Thus twelve calls certify the two marginal tails, while fourteen
certify the stronger joint target. The distinction matters because
two marginal bounds below $1\%$ alone only give a joint bound below
$2\%$. This gap is exhibited by the qubit depth study below.

\begin{figure*}[t]
\centering
\subfloat[Probability-weighted mean over measurement histories.
\label{fig:tail_tolerance_mean}]{%
\includegraphics[width=0.485\textwidth]{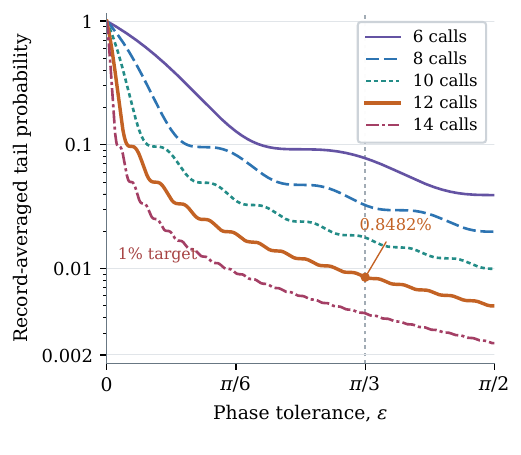}}
\hfill
\subfloat[Maximum over measurement histories.
\label{fig:tail_tolerance_worst}]{%
\includegraphics[width=0.485\textwidth]{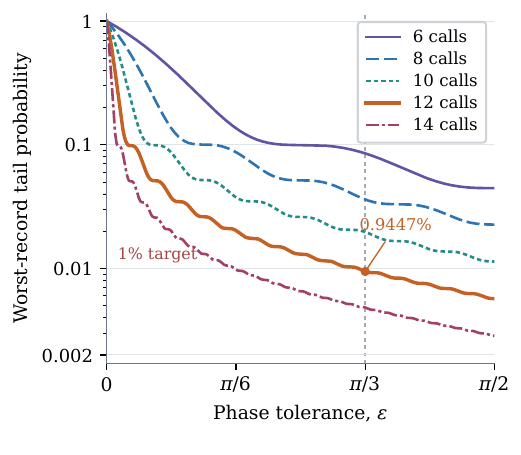}}
\caption{Modular phase-error exceedance probability versus tolerance
for the ideal vacuum-input qubit protocol. The balanced schedules use
$r=3,\ldots,7$ rounds per stabilizer, or $2r=6,\ldots,14$ total switch
calls, and retain every control outcome. The two panels show
Eqs.~\eqref{eq:tail_kpi_average} and~\eqref{eq:tail_kpi_maximum}
as functions of the window half-width. The statistics coincide for $p$ and $q$.
The average includes every history with its actual probability.
The horizontal and vertical guides indicate the $1\%$ target and
$\epsilon=\pi/3$. }
\label{fig:tail_tolerance}
\end{figure*}

To resolve the full tail profile, vary the modular phase-window
half-width $\epsilon$ rather than retaining only the value $\pi/3$.
For the vacuum-input qubit protocol define
\begin{align}
 P_{\mathrm{av}}(\epsilon)
 &=\sum_h p_h E_p^{(\epsilon)}(h),\label{eq:tail_kpi_average}\\
 P_{\max}(\epsilon)
 &=\max_h E_p^{(\epsilon)}(h).\label{eq:tail_kpi_maximum}
\end{align}
The same statistics hold for $q$ by symmetry. Figure~\ref{fig:tail_tolerance}
compares the mean tail with the worst-history tail as the window widens.
Only the latter certifies every retained output. The oscillations
reveal the finite filter's sidelobes, and the gap between the two
curves shows why a favorable average is insufficient.

Table~\ref{tab:tail_depth} evaluates the complete qubit record sets
at the fixed window $\pi/3$. For even dimensions the vacuum joint
spectral density factorizes, and the two-axis posterior retains this
factorization. For $d=2$ the exact joint tail is therefore
\begin{equation*}
 E_{\cup}(h)=E_p(h)+E_q(h)-E_p(h)E_q(h).
\end{equation*}

\begin{table}[t]
\centering
\caption{The impact of the depth of the adaptive quantum switch filtering on modular tails and energies}
\label{tab:tail_depth}
\footnotesize

\setlength{\tabcolsep}{4pt}
\begin{tabular}{@{}rrrr@{}}
\toprule
Calls & $\max_h E_{p,q}(h)$ (\%) & $\max_h E_{\cup}(h)$ (\%) & Mean photons\\
\midrule
6  & 8.52 & 16.32 & 66\\
8  & 3.61 & 7.09  & 267\\
10 & 1.97 & 3.90  & 1071\\
12 & 0.94 & 1.88  & 4288\\
14 & 0.48 & 0.96  & 17156\\
\bottomrule
\end{tabular}
\end{table}

These data show how the sidelobes decrease with depth.
A well-squeezed source can still fail the tail criterion, and
the marginal target is reached before the joint target. Suppressing the tails expands the displacement range. The resulting
energy cost can be separated from the final frame correction by an
exact ensemble identity.
For the same two-axis instrument acting on any finite-energy input with
mean photon number $\bar n_{\mathrm{in}}$, displace the output envelope
by $(-c,-c)$, where $c=(m-1)\ell_d/2$, and average over all records.
Before the final record-dependent frame correction,
\begin{equation}
 \bar n_{\mathrm{cent}}
 =\bar n_{\mathrm{in}}+\frac{\pi d}{6}(m^2-1)
 =\bar n_{\mathrm{in}}+\frac{\pi d}{6}(4^r-1).
 \label{eq:tail_exact_energy}
\end{equation}

One additional round per stabilizer approximately quadruples the
leading displacement energy.  This energy
identity holds for any finite-energy input, whereas the tail
certificate uses vacuum.

The conditional mean photon number also varies with the measurement
history. For the centered output $\rho_h^{\mathrm{bin}}$ in the reference-phase frame,
define
\begin{align}
 \bar n_h&=\Tr(\hat n\rho_h^{\mathrm{bin}}),\qquad
 \bar n=\sum_h p_h\bar n_h,\label{eq:energy_kpi_mean}\\
 \sigma_{\mathrm{rec}}^2
 &=\sum_h p_h(\bar n_h-\bar n)^2.\label{eq:energy_kpi_dispersion}
\end{align}

\begin{figure*}[t]
\centering
\subfloat[Mean photon number with record standard deviation
$\pm\sigma_{\mathrm{rec}}$.\label{fig:energy_mean_dispersion}]{%
\includegraphics[width=0.485\textwidth]{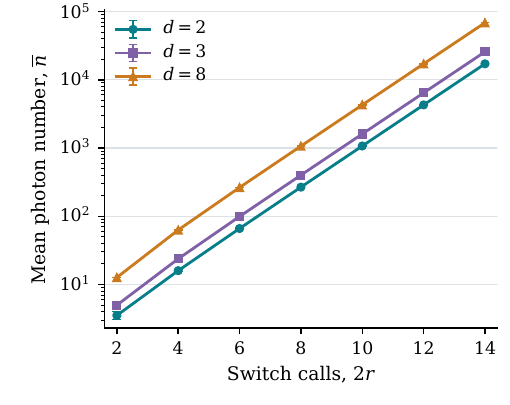}}
\hfill
\subfloat[Relative dispersion of conditional mean photon number
across records.\label{fig:energy_relative_dispersion}]{%
\includegraphics[width=0.485\textwidth]{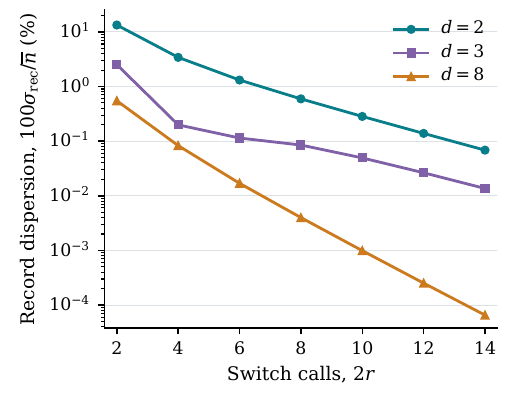}}
\caption{Energy performance indicators of the ideal vacuum-input,
two-stabilizer dyadic source for $d=2,3,8$.
Each point includes all $m^2=4^r$ histories with their Born weights,
after geometric centering and the modular correction used in the
tail analysis. The horizontal axis counts both stabilizer blocks,
$2r$ switch calls. Error bars in the left panel show one standard
deviation of conditional mean energies across records, defined by
Eqs.~\eqref{eq:energy_kpi_mean} and~\eqref{eq:energy_kpi_dispersion}.
The right panel shows their relative size when they are smaller than
the plotting symbols. The finite sums include every record with its Born weight.}
\label{fig:energy_record_kpis}
\end{figure*}

Figure~\ref{fig:energy_record_kpis} compares the ensemble mean with
its variation across histories. The relative spread becomes small
as the mean rises: the large photon cost is shared by the source
ensemble, rather than caused by a few extreme records. The bars
describe variation of conditional mean energies, not photon-number
uncertainty within an individual state.

\subsection{Logical content and adaptive target preparation}
\label{sec:logical_target_stage}

The preceding bounds establish the quality of the grid and its
modular correction window. They leave the encoded logical state
undetermined, because stabilizers act identically on all logical
basis states. We now ask how to bring the same finite-energy mode
close to logical $|0\rangle_L$. This requires identifying its logical
content, choosing a physical correction that changes it, and checking
what that correction does to the previously certified syndrome
distribution. The additional measurement record must be retained in
this assessment.

To identify the logical content of a physical output, we use a fixed
stabilizer-subsystem decomposition
\cite{shaw2024subsystem,pantaleoni2023zak}.
Put $a=a_d$, $\ell=\ell_d$, $\mathcal C=[-a/2,a/2)^2$, and define
\begin{equation}
 (\mathcal Z\psi)_j(s,t)=\frac1{\sqrt a}
\sum_{n\in\mathbb Z}e^{-\ii t(aj+\ell n)}
 \psi(s+aj+\ell n).
 \label{eq:logical_zak}
\end{equation}
Here $j=0,\ldots,d-1$ labels the logical basis, while $(s,t)$ labels
the continuous syndrome. The map is unitary from the oscillator to
$\mathbb C^d\otimes L^2(\mathcal C)$, so both factors describe the
same physical mode. Tracing out the syndrome defines its logical state,
\begin{equation*}
 \mathcal D(\rho)=\Tr_{\mathcal C}(\mathcal Z\rho\mathcal Z^\dagger).
\end{equation*}
This decoder is used only to assess the output. The preparation circuit
requires no physical Zak-transform gate.

In this representation, the target is specified by the logical
reduction rather than by one oscillator wavefunction. We quantify it
by $F_0(\rho)=\langle0|\mathcal D(\rho)|0\rangle$. If $F_0=1$, the
logical factor is exactly $|0\rangle_L$ and is uncorrelated with the
remaining gauge state. Below we use the same fidelity to quantify
approximate factorization. The gauge envelope is allowed to depend
on the measurement record, while the physical output must retain
finite energy.

The first question is whether the source record and a logical
rotation already suffice. The following proposition shows why they
do not yield an exact pure target: the stabilizer filters localize
the syndrome while leaving logical--syndrome correlations in the
finite-depth outputs.

\begin{proposition}[Logical information and a finite-depth obstruction]
\label{prop:logical_fiber}
Let $v_j=(\mathcal Z\phi_{1/2})_j$ and
$b_{xy}(s,t)=A_x(e^{-\ii\ell t})A_y(e^{\ii\ell s})$.
The uncorrected conditional state's logical density matrix is exactly
\begin{equation}
 [\rho^L_{xy}]_{jk}=\frac1{p_{xy}}
 \int_{\mathcal C}|b_{xy}(s,t)|^2
 v_j(s,t)v_k(s,t)^*\,\dd s\dd t.
 \label{eq:logical_density}
\end{equation}
Thus stabilizer filters reweight the syndrome distribution without
changing the normalized logical vector at a fixed syndrome.
After any finite displacement $T_q(u)T_p(v)$, replace $b_{xy}$ and
the vacuum fiber in this integrand by their values at $(s-u,t-v)$.
The additional common phase cancels. For vacuum input, every nonzero
finite polynomial filter in $U,V$, followed by such a displacement,
has a positive-definite decoded logical density matrix for $d\ge2$.
Consequently, no subsequent correction acting only as a logical
unitary can produce an exact prescribed pure logical state at finite depth.
\end{proposition}

The obstruction applies to operations acting only on the logical
factor. For the decoded source state $\rho_h^L$ in its known frame,
any such record-dependent unitary obeys
\begin{equation}
 \langle0|W_h\rho_h^LW_h^\dagger|0\rangle
 \le\lambda_{\max}(\rho_h^L),
 \label{eq:logical_unitary_bound}
\end{equation}
with equality when a dominant eigenvector is aligned with logical
zero. Since the source logical state is full rank, this ceiling is
strictly below one.  The proof is in
Section~\ref{sec:logical_methods}. This limitation does not apply to
general operations that couple the logical and gauge factors.

\begin{figure*}[t]
 \centering
 \includegraphics[width=.97\textwidth]{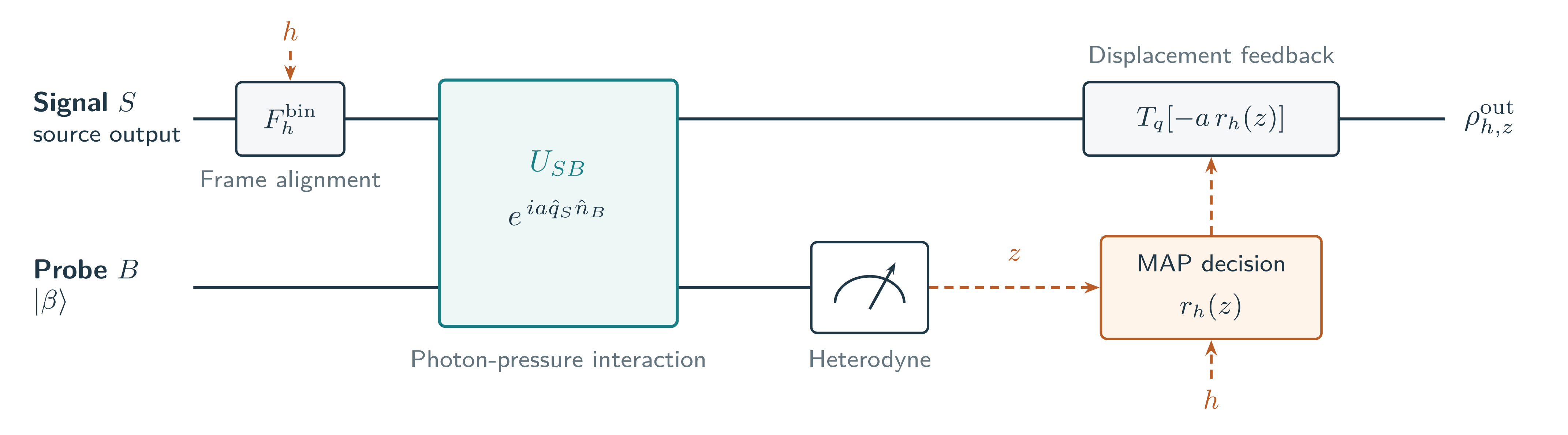}
 \caption{Physical bosonic correction and its two conditioning levels.
 The signal is the only retained quantum output. An ordinary coherent
 probe interacts with it through the indicated nonlinear gate, is
 heterodyned, and supplies $z$ to a classical controller that also
 knows $h$. The controller implements Eq.~\eqref{eq:bosonic_map_rule}.
  }
 \label{fig:bosonic_target_circuit}
\end{figure*}

To change the logical spectrum, the correction must therefore go
beyond a logical rotation. We use an ancillary bosonic mode to acquire
information about the logical residue, then use its measurement
outcome to select a displacement toward the target. This supplies a
physical mechanism for changing the logical content, whose effect on
the syndrome must be assessed at the same time. Figure~\ref{fig:bosonic_target_circuit} implements this mechanism
with a coherent probe, using the logical--gauge viewpoint motivated
by Ref.~\cite{koudia2025crosstalk}. Let $\rho_h=\rho_h^{\rm bin}$ be
the source state in the frame aligned to the reference phases. The original record $h$
specifies this input, and the probe supplies an additional heterodyne
outcome $z$. The complete output must consequently be conditioned on
$(h,z)$, while $(s,t)$ continues to denote the syndrome coordinates.

Prepare a probe mode $B$ in $|\beta\rangle_B$, with real $\beta>0$
and $N=\beta^2$, and apply
\begin{equation*}
 U_{SB}=\exp(\ii a\hat q_S\hat n_B),\qquad a=a_d.
\end{equation*}
An effective Hamiltonian $H=-g\hat q_S\hat n_B$ for time $\tau$
with $g\tau=a$ implements this sign convention. This nonlinear
photon-pressure interaction is an additional resource beyond the
source. Its modular-measurement and logical-qubit-readout principles
have been studied in circuit QED~\cite{weigand2020photonpressure}.
The probe is obtained by displacing ordinary bosonic vacuum, without a GKP
ancilla. At $q=s+aj+\ell n$, it becomes
\begin{equation*}
 |\beta\rangle_B\longmapsto
 |\beta e^{\ii as}\omega^j\rangle_B,\qquad
 \omega=e^{2\pi\ii/d}.
\end{equation*}
The probe phase carries the logical residue $j$, blurred by the
position syndrome $s$. The lattice index $n$ drops out. Heterodyne
detection supplies a noisy estimate of that phase. A signal
displacement $T_q(-ar)$ then moves residue $r$ to logical zero while
leaving the modular coordinates unchanged. We next determine which
$r$ to choose from the complete record. This is a fixed-order
nonlinear measurement-and-feedback circuit with all outcomes retained.
Its two physical modes are the signal and the probe. The logical and
gauge factors remain coordinates of the signal Hilbert space.

To evaluate this correction on the actual mode, rather than on an
ideal logical basis alone, use the heterodyne POVM
$|z\rangle\langle z|\,\dd^2z/\pi$. It gives the signal Kraus density
and normalized output
\begin{align}
 K_z&=\frac{e^{-(|z|^2+N)/2}}{\sqrt\pi}
       \exp[\beta z^*e^{\ii a\hat q_S}],
 \label{eq:bosonic_kraus}\\
 p_h(z)&=\Tr(K_z\rho_hK_z^\dagger),\qquad
 C_{h,z}=T_q[-a r_h(z)],\nonumber\\
 \rho^{\rm out}_{h,z}
 &=\frac{C_{h,z}K_z\rho_hK_z^\dagger C_{h,z}^\dagger}{p_h(z)}.
 \label{eq:bosonic_conditional_state}
\end{align}
Section~\ref{sec:methods} establishes positive normalization and finite energy for
every finite readout. The remaining choice is the feedback residue
$r_h(z)$.

The same subsystem decomposition now supplies that choice. For a
pure source put $g_{h,j}=(\mathcal Z\psi_h)_j$ and
$w_{h,j}=|g_{h,j}|^2$, normalized by
$\sum_j\int_{\mathcal C}w_{h,j}=1$. Define
\begin{align*}
 \Lambda_j(s,z)&=\frac1\pi
  e^{-|z-\beta e^{\ii(as+2\pi j/d)}|^2},\\
 A_{h,j}(z)&=\int_{\mathcal C}w_{h,j}(s,t)
                    \Lambda_j(s,z)\,\dd s\dd t.
\end{align*}
Here $\Lambda_j$ is the probe likelihood for residue $j$ at syndrome
$s$, and $A_{h,j}$ combines it with the known source distribution.
Since $p_h(z)=\sum_jA_{h,j}(z)$, the posterior probability of residue
$j$ is $A_{h,j}(z)/p_h(z)$. Choosing the shift $r$ makes precisely
that posterior population the logical-zero fidelity. Maximizing it
therefore fixes the feedback and its achieved target overlap:
\begin{align}
 r_h(z)&\in\operatorname*{arg\,max}_{0\le j<d}A_{h,j}(z),
 \label{eq:bosonic_map_rule}\\
 F_{0|h,z}&=\langle0|\mathcal D(\rho^{\rm out}_{h,z})|0\rangle
       =\frac{\max_j A_{h,j}(z)}{\sum_j A_{h,j}(z)}.
\notag
\end{align}
Ties are resolved by the smallest residue. The optimality of this rule is restricted to residue-displacement
corrections. Methods gives the full logical matrix,
including coherences. For mixed sources the same rule uses the
diagonal Zak density in place of $w_{h,j}$.

The fidelity now has a second, directly related role: it controls
how nearly the corrected mode separates into the desired logical
factor and a gauge state. Write its joint subsystem state as
\begin{align*}
 \Omega_{h,z}&=\mathcal Z\rho^{\rm out}_{h,z}\mathcal Z^\dagger,\\
 \sigma_{G,h,z}&=\frac{\langle0|\Omega_{h,z}|0\rangle}{F_{0|h,z}}.
\end{align*}
The numerator is the gauge block associated with logical zero, and
its trace is $F_{0|h,z}$. The feedback rule guarantees
$F_{0|h,z}\ge1/d$, so this normalized gauge state is well defined for
every finite readout. Projecting a purification onto that logical
component gives the bound proved in Methods,
\begin{equation}
 \frac12\left\|\Omega_{h,z}
 -|0\rangle\langle0|\otimes\sigma_{G,h,z}\right\|_1
 \le\sqrt{1-F_{0|h,z}}.
 \label{eq:bosonic_conditional_decoupling}
\end{equation}
Thus the target fidelity also bounds the residual departure from a
logical-zero product state. The gauge state in this comparison is
constructed from the output itself and may vary with both $h$ and $z$.
Its definition is analytical, with no extra measurement or
postselection in the circuit.

To relate this logical improvement to the source guarantees, we must
next evaluate the grid and tail quality of the same corrected mode.
Although the residue displacement preserves modular coordinates,
the probe measurement reweights their distribution. For grid
quality all logical residues contribute: the diagonal of the gauge
marginal $\Tr_L\Omega_{h,z}$ is the conditional syndrome density
\begin{equation}
 \mu_{h,z}(s,t)=
 \frac{\sum_jw_{h,j}(s,t)\Lambda_j(s,z)}{p_h(z)}.
 \label{eq:bosonic_conditional_gauge}
\end{equation}
The same posterior determines the grid and tail qualities of the
corrected mode:
\begin{align*}
 \nu_p(h,z)&=\int_{\mathcal C}e^{-\ii\ell t}\mu_{h,z}\,\dd s\dd t,
 \\
 \nu_q(h,z)&=\int_{\mathcal C}e^{\ii\ell s}\mu_{h,z}\,\dd s\dd t,
 \\
 E_q(h,z)&=\int_{\mathcal C}{\bf1}_{|s|>a/6}\mu_{h,z}\,\dd s\dd t,
 \\
 E_p(h,z)&=\int_{\mathcal C}{\bf1}_{|t|>a/6}\mu_{h,z}\,\dd s\dd t,
 \\
 E_\cup(h,z)&=\int_{\mathcal C}
 {\bf1}_{\{|s|>a/6\}\cup\{|t|>a/6\}}\mu_{h,z}\,\dd s\dd t.
\end{align*}
The relative squeezing follows from Eq.~\eqref{eq:relative} using
these moments. These conditional quantities assess the corrected
mode. Applying the incoming squeezing and tail bounds therefore requires
accounting for this measurement reweighting.

The conditional formulas therefore assess logical fidelity,
logical--gauge decoupling, and grid quality on one and the same
physical output. Their values can nevertheless vary with $z$.
For this instrument, a uniform guarantee over source histories is
obtained after averaging over the probe readout at each fixed $h$.
The next theorem connects that averaged output back to the source
certificates: it preserves the full modular law and bounds the
remaining logical error.

\begin{theorem}[Bosonic readout with all outcomes accepted]
\label{thm:bosonic_average}
For every integer $d\ge2$, finite $N>0$, and finite-energy input
$\rho_h$, the circuit produces a finite-energy state for every
finite $z$. Let
\begin{equation*}
 \bar\rho_h^{\rm out}
 =\int_{\mathbb C}p_h(z)\rho^{\rm out}_{h,z}\,\dd^2z.
\end{equation*}
For every bounded spectral function $f$ of the commuting stabilizers,
\begin{equation}
 \Tr[f(U,V)\bar\rho_h^{\rm out}]=\Tr[f(U,V)\rho_h].
 \label{eq:bosonic_spectral_preservation}
\end{equation}
The logical-zero fidelity of this averaged state obeys
\begin{align}
 \bar F_{0|h}&\ge1-E_q^{(\pi/3)}(h)-\eta_d(N),\nonumber\\
 \eta_d(N)&=\exp\!\left[-N\sin^2\!\left(\frac{2\pi}{3d}\right)\right].
 \label{eq:bosonic_average_fidelity}
\end{align}
These statements hold separately for every source history $h$.
\end{theorem}

For instance, $\eta_d(N)\le10^{-3}$ is guaranteed by
\begin{equation*}
 N\ge\frac{\log 1000}{\sin^2[2\pi/(3d)]}.
\end{equation*}
Combining this with the fourteen-call source yields, for every $h$,
\begin{equation*}
 \bar F_{0|h}>99.4\%,\qquad
 E_\cup(\bar\rho_h^{\rm out})<0.97\%,
\end{equation*}
with exactly the source's stabilizer moments and squeezing. The
same projection argument also gives a decoupling bound for this
averaged state. Both conclusions concern the average over $z$ for
each $h$. Other source depths, including eight calls, enter through
their own incoming tail bounds.
The extra probe, nonlinear gate, heterodyne, and feedback are not
included in the source call count.

The averaged guarantee cannot be promoted to every complete record.
Near $z=0$, the probe reveals little logical information. Rare large
readouts can amplify an initially small modular tail.
Propositions~\ref{prop:bosonic_weak_readout} and
\ref{prop:bosonic_tail_obstruction} establish these effects on
positive-probability outcome regions. They limit the specified
finite-probe instrument and residue feedback, not every possible
bosonic reset.

The simulations examine the individual outputs underlying this
averaged guarantee. Fidelity tests both agreement with logical zero
and the product-state bound above. To distinguish that target
agreement from logical mixedness, we also evaluate
\begin{equation}
 \mathcal P_{h,z}=\Tr[(\rho^L_{h,z})^2],\qquad
 \rho^L_{h,z}=\mathcal D(\rho^{\rm out}_{h,z}).
 \label{eq:corrected_logical_purity}
\end{equation}
For the pure source states and ideal conditional operations considered
here, the full oscillator state remains pure. Mixedness of its
logical reduction therefore arises from correlations with the gauge.
Purity diagnoses those correlations, but does not identify the
logical vector: a nearly pure superposition can still have poor
overlap with logical zero. This is why the purity in
Eq.~\eqref{eq:corrected_logical_purity} is reported alongside the
target fidelity.

\begin{figure*}[t]
 \centering
 \includegraphics[width=.96\textwidth]{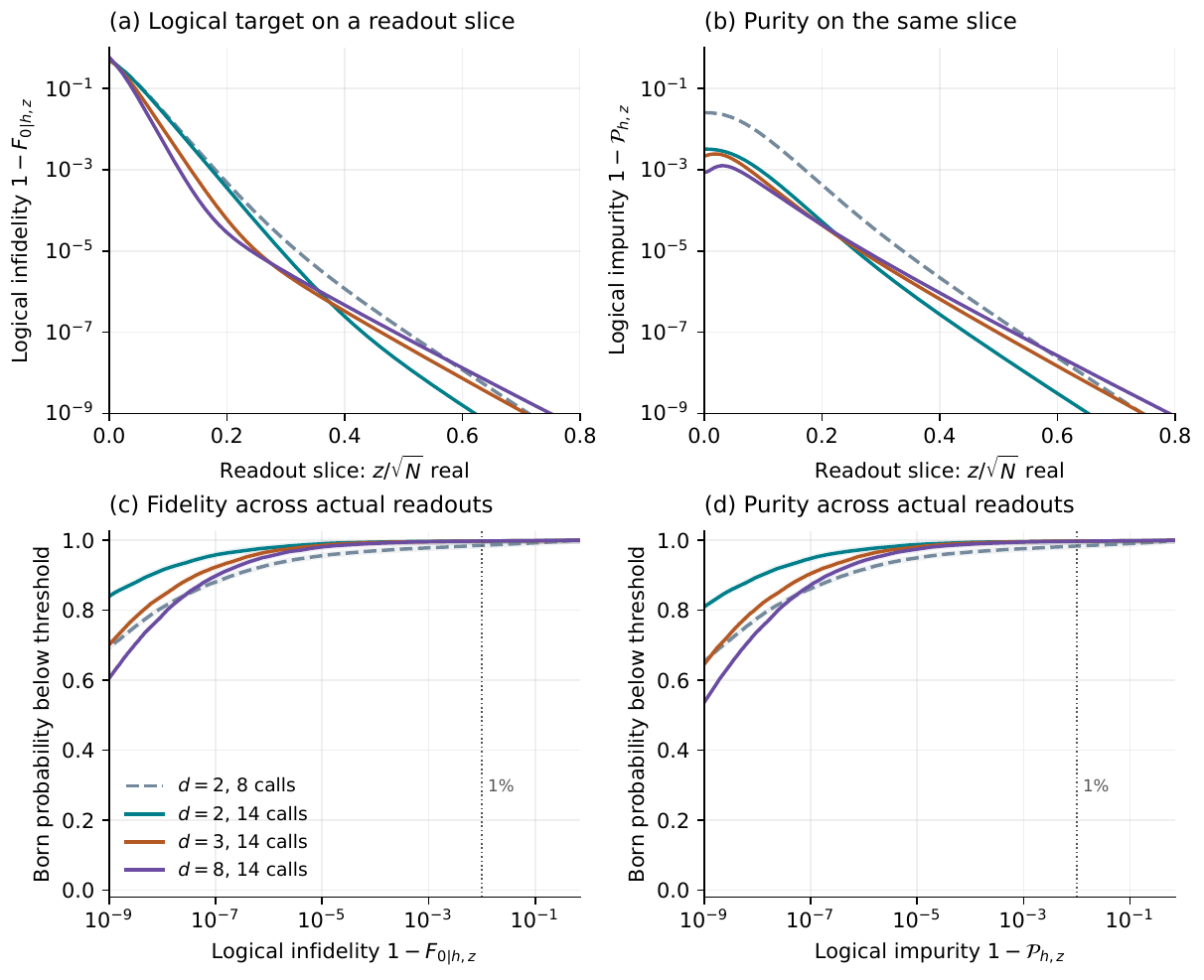}
 \caption{Decoded logical quality after the bosonic-probe circuit.
 All panels use the source history $h=(0,m/2)$ in the Fourier-bin
 frame. The qubit is shown at eight and fourteen source calls. The
 qutrit and eight-level code use fourteen calls. Probe energies are
 $N=10,17,104$ for $d=2,3,8$, respectively. The top panels show logical infidelity
 and impurity at individual readouts along the real slice $z/\sqrt N$.
 The bottom panels show cumulative distributions from
 $20\,000$ Born-distributed heterodyne samples per case. Shading is a
 sampling-only $95\%$ uniform confidence band for each curve. The
 dotted guides mark one-percent infidelity or impurity. }
 \label{fig:corrected_logical_performance}
\end{figure*}

Figure~\ref{fig:corrected_logical_performance} shows both quantities
for the same corrected outputs. The readout slices expose weak
measurements near the origin, where high incoming purity need not
give high target overlap. The Born-weighted distributions show that
high fidelity and purity are typical at the illustrated operating
points, while the shallower qubit source has a broader residual-error
distribution. These representative histories illustrate the
conditional behavior. The bound over all source histories is given by
Theorem~\ref{thm:bosonic_average}.

These plots characterize the same conditional states used to derive
the feedback and decoupling bound.  Together, the analysis specifies the logical content of each output
and the level of conditioning at which the grid-and-target guarantee
can be stated uniformly.

\section{Discussion}
\label{sec:comparison}

\subsection{Indefinite causal order and deterministic preparation}

The preparation source combines coherent control of the order of
Gaussian operations with adaptive measurement and feedforward.
Each switch coherently combines a parity rotation followed by a
displacement with the reverse order~\cite{switch}. Control readout
converts interference between these amplitudes into an oscillator
filter. Successive calls remain sequential and use classical
feedforward, while coherent order control acts within each primitive.

The role of this coherence is explicit in the conditional operation.
For one round, write $A=T_j(b)P$, $B=PT_j(b)$, and
$K=K_{s,\varphi}^{(j)}(b)$ as in Eq.~\eqref{eq:K}. Then
\begin{align*}
 4K\rho K^\dagger={}&A\rho A^\dagger+B\rho B^\dagger\\
 &+s e^{\ii\varphi}A\rho B^\dagger
  +s e^{-\ii\varphi}B\rho A^\dagger.
\end{align*}
The cross terms carry the phase and sign selected by the control
readout. Classically sampling the orders retains only the diagonal
contributions. Every classical trajectory from vacuum remains a
displaced vacuum under this source's gates. Coherent order control
and measurement produce the non-Gaussian superposition used for grid
formation. These joint operations supply the resource beyond the two
Gaussian gates inserted into the switch.

For fixed parity and displacement, Eq.~\eqref{eq:cd} also gives an
exact fixed-order realization using a controlled displacement and
parity. This realization has the same control statistics and
conditional oscillator states for arbitrary inputs, including the
non-Gaussian states entering later rounds. The equivalence identifies
the preparation instrument, while its physical implementations can
have different control requirements and resource costs.

This distinction motivates a photonic implementation based on
coherent routing. A displacement coherently conditioned on an
independently encoded photonic qubit is a joint quantum operation,
which an ordinary displacement selected by a classical signal does
not provide. In architectures based on passive linear optics,
measurement-induced entangling gates can require ancillary photons,
photodetection, feedforward, and heralded success~\cite{knill2001linear}.
If a controlled displacement is synthesized from such probabilistic
primitives, their resource and acceptance costs become an
implementation bottleneck.

A physical quantum switch places the coherent control in the routing
through unconditional parity and displacement operations.
Photonic quantum switches demonstrate the use of path control to
superpose operation orders on another degree of freedom of the same
carrier~\cite{rubino2017}. In a suitable encoding, this approach may
circumvent the need for a separately heralded controlled-displacement
gate by transferring the control requirement to coherent routing and
interference. Provided that routing and control readout preserve the
target, retaining both complementary readout outcomes introduces no
additional postselection in the ideal preparation instrument.

This possible benefit depends on the physical encoding and must be
assessed against a fixed-order realization using the same resources.
Control and target degrees of freedom of one carrier can also admit
fixed-order controlled operations. Moreover, routing a single photon
does not by itself establish coherent routing and repeated readout of
an independently encoded optical field oscillator. The present
results therefore motivate this implementation route without
establishing a general advantage of indefinite causal order over
the equivalent controlled-displacement circuit.

Deterministic grid preparation additionally requires using both
complementary control outcomes throughout the adaptive sequence.
The phase rule incorporates every recorded sign into the subsequent
filters, producing a known conditional state for each complete
source history. Coherent order interference supplies the elementary
preparation operation, while the adaptive schedule and vacuum
spectral bounds certify its grid and modular-tail quality for every
source history at finite depth.

\subsection{Grid quality, logical targeting, and photon cost}

The tail criterion measures the weight outside a modular correction
window, which grid squeezing alone does not fix. The qubit
window follows Ref.~\cite{terhal}, while its qudit extension keeps
the same size relative to the logical lattice spacing. This gives
the prepared states a geometric error-correction interpretation
without a noise model. Deeper switch filtering suppresses the
sidelobes at a photon cost quantified by Eq.~\eqref{eq:tail_exact_energy}
and the record statistics in Fig.~\ref{fig:energy_record_kpis}.

Importantly, the switch source certifies the grid while allowing its encoded
logical state to depend on the record. The subsequent bosonic probe
addresses the additional task of targeting the logical-zero state. Its
nonlinear interaction, heterodyne readout, and displacement feedback
form a circuit with fixed causal order. By
Theorem~\ref{thm:bosonic_average}, averaging its readout separately
for each source history preserves the source's modular distribution
and gives the logical-fidelity bound. Individual probe outcomes
can retain logical uncertainty or amplify a modular tail. Indeed, the logical-unitary obstruction explains why this additional
operation is needed within the stated correction class. High
logical-zero fidelity also bounds residual logical--gauge
correlations, with a gauge state constructed from the corrected
output.

\subsection{Relation to other GKP preparation methods}

Ancilla-assisted GKP preparation provides quantitative comparisons
through grid squeezing, modular tails, logical targeting, and
oscillator energy~\cite{terhal,sensor,measurementfree,brockqudits}.
Table~\ref{tab:literature_preparation} lists representative published
operating points together with their input resources and conditioning
rules. The present work retains every control record
and certifies grid and tail quality separately for each history. Its
additional logical-target guarantee averages over the probe outcome
for each fixed source history.

\begin{table*}[t]
\centering
\footnotesize
\setlength{\tabcolsep}{3.5pt}
\renewcommand{\arraystretch}{1.16}
\caption{Representative GKP preparation protocols.}
\label{tab:literature_preparation}
\begin{tabular}{@{}
>{\raggedright\arraybackslash}p{0.18\textwidth}
>{\raggedright\arraybackslash}p{0.25\textwidth}
>{\raggedright\arraybackslash}p{0.23\textwidth}
>{\raggedright\arraybackslash}p{0.29\textwidth}
@{}}
\toprule
Protocol & Platform, input, and operations
& Acceptance or heralding & Output at the stated operating point\\
\midrule
\multicolumn{4}{@{}l}{\textbf{Ideal theoretical constructions}}\\
\addlinespace[2pt]
Present protocol, six calls
& Bosonic vacuum and a control qubit, three switches per stabilizer
& unit acceptance over all histories
& Certified $>12.9$~dB on both axes for every $d\ge2$ and every history. Qubit minimum $13.35$~dB at $\bar n\simeq66$\\
\addlinespace[3pt]
Present protocol, twelve calls
& Vacuum, six switches per stabilizer for every integer $d\ge2$
& unit acceptance over all histories
& $E_p,E_q<0.95\%$ for every record. Qubit $\bar n\simeq4.3\times10^3$\\
\addlinespace[3pt]
Terhal--Weigand~\cite{terhal}
& Circuit-QED proposal with a squeezed seed and eight adaptive measurements of fixed strength
& Approximately $94\%$ pass the stated momentum-tail test
& One-percent momentum-tail threshold evaluated in the infinite-input-squeezing limit\\
\addlinespace[3pt]
Hastrup \emph{et al.}~\cite{measurementfree}
& Ion or cavity proposal for $d=2$ with $11.5/16.6$~dB input squeezing and two/three coherent rounds
& Deterministic without measurement or postselection
& $11.5/16.6$~dB on both axes, with target-state fidelity $93.5/99.3\%$, respectively\\
\addlinespace[3pt]
Erk{\i}l{\i}\c{c} \emph{et al.}~\cite{erkilic2026}
& Optical proposal with $2.33$~dB seeds, six heralded steps per cat, and two-cat breeding
& $P_{\rm cat}=1.56\times10^{-4}$ per resource, followed by homodyne conditioning
& Reported $10$~dB GKP squeezing for the near-zero homodyne example\\
\midrule
\multicolumn{4}{@{}l}{\textbf{Experimental implementations}}\\
\addlinespace[2pt]
Fl{\"u}hmann \emph{et al.}~\cite{fluhmann2019}
& Trapped-ion motion with a $7.8$~dB squeezed seed and modular measurements
& Nominal postselection probability $3/8$ or $3/16$, depending on target
& Logical state-creation-and-readout fidelity $87.3\pm0.7\%$\\
\addlinespace[3pt]
Campagne-Ibarcq \emph{et al.}~\cite{campagne2020}
& Microwave cavity initialized in vacuum, with about $20$ rounds of measurement and feedback to reach steady state
& Unconditional stabilization of a logically mixed GKP manifold
& Simulation-inferred peak squeezing $7.4$--$9.5$~dB and $\bar n=8.6$--$10.2$\\
\addlinespace[3pt]
Brock \emph{et al.}~\cite{brockqudits}
& Microwave cavity initialized in vacuum, depth-eight optimized qubit--oscillator circuit, and target envelope $\Delta=0.32$
& Coherent preparation of specified $d=3,4$ states without heralding
& Pauli-target oscillator fidelities $74$--$87\%$ ($d=3$), $83$--$94\%$ ($d=4$)\\
\addlinespace[3pt]
Larsen \emph{et al.}~\cite{larsen2025}
& Integrated photonics with four inputs squeezed by $10,10,8,8$~dB before loss and three photon-number-resolving detectors
& $(3,3,3)$ herald with probability $2.9\times10^{-4}$ before filtering and $\simeq1.48\times10^{-4}$ retained
& Measured symmetric effective squeezing of $0.62\pm0.02$~dB for a rectangular logical state\\
\bottomrule
\end{tabular}
\end{table*}

Modular tails provide the most direct comparison with
Ref.~\cite{terhal}. Its eight-round adaptive protocol assigns
approximately $94\%$ probability to records with a momentum tail
below $1\%$ outside the corrected window
$|p_{\rm mod}|\le\sqrt{\pi}/6$. That quality distribution is evaluated
in the infinite-input-squeezing limit, while the contribution from finite
input squeezing in the other quadrature is treated separately.
For the same qubit window, the present twelve-call source guarantees
$E_p,E_q<0.95\%$ for every history from vacuum. The bound also extends
to every integer $d\ge2$ using the window $a_d/6$. The comparison
therefore specifies both the number of quadratures certified and the
coverage over measurement histories.

Grid squeezing gives a complementary comparison at $d=2$.
Hastrup \emph{et al.}~\cite{measurementfree} obtain $11.5$ and
$16.6$~dB in both quadratures using two and three coherent rounds,
respectively, with corresponding input squeezing of $11.5$ and
$16.6$~dB. The present six-call source starts from vacuum and has an
evaluated minimum of $13.35$~dB over all histories in both
quadratures.  In particular, the measurement-free construction prepares
specified logical targets, whereas the switch source alone allows
the logical state to depend on the record.

Fidelity comparisons require the target state and conditioning to
be specified. Brock \emph{et al.}~\cite{brockqudits} report
oscillator-state fidelities of $74$--$87\%$ for qutrit Pauli targets
and $83$--$94\%$ for ququart Pauli targets with envelope parameter
$\Delta=0.32$. These experimental fidelities test agreement with a
particular finite-energy wavefunction. Our bosonic-probe bound
concerns the decoded logical state, leaves the gauge state free,
and averages over the probe outcome separately for every source
history. It therefore addresses a different criterion. A numerical
ranking would require a common target, conditioning rule, and
choice of ideal or experimental evaluation.

Photon cost is especially relevant when strengthening the uniform
tail certificate. For $d=2$, the centered ensemble mean increases
from approximately $66$ photons with six calls to
$4.3\times10^3$ with twelve calls. Ref.~\cite{terhal} reports fewer
than $25$ photons for its eight-round example with finite input
width $\Delta=0.2$. The figures
characterize the respective preparation choices and do not
establish energy optimality. An energy comparison at a common
quality threshold must include the input resource, both quadratures,
and the required coverage over histories. Optical approaches add
resource-heralding and homodyne-conditioning requirements that are
also identified in the table~\cite{weigand,erkilic2026}.

\subsection{Physical implementation and resource requirements}

The established guarantees concern ideal coherent control of
parity--displacement order, adaptive readout, and exact feedforward,
at finite circuit depth and oscillator energy. With $r$ calls per
stabilizer, the largest displacement inside a switch is
$b_{\max}=2^{r-2}\ell_d$. It grows from $2\ell_d$ for the six-call
source to $32\ell_d$ for the fourteen-call source. Lower-energy
schedules must preserve the required localization in both quadratures
for every history.
Equation~\eqref{eq:tail_exact_energy} fixes the displacement
contribution at a given schedule, so replacing vacuum by a squeezed
seed alone cannot lower the centered ensemble energy.

In the cavity-QED proposal of Ref.~\cite{procopio}, an atom traverses
two cavities in a coherent superposition of opposite orders, coupling
to each field through a Jaynes--Cummings interaction. A field-based
GKP source would require both gate regions to address one cavity
mode. Parity on one mode commutes with displacement on another, so
assigning one gate to each field would give identical ordered
products. A shared mode could store the state while a fresh atom
supplies the path control for each round.

Guided atomic Sagnac interferometry~\cite{moan2020sagnac} offers a
second geometry. The atom's horizontal propagation direction could
control the order of the two operations, while a confined vertical
motional mode stores the GKP state. Half a period of harmonic
evolution gives parity up to a global phase, and a phase-controlled
optical force could displace the mode. Both operations must act on
the same vertical oscillator, and the two paths must return it to a
common quadrature frame. In this realization, $\bar n$ counts motional
quanta, with excitation energy $\hbar\omega_z\bar n$, where $\omega_z$
is the vertical trapping frequency.

Recent experiments support the repeated-circulation component of
this proposal. Beydler \emph{et al.}~\cite{beydler2024sagnac}
observed interference after two orbits over $0.6$~s with $25\%$
visibility. Pandey \emph{et al.}~\cite{pandey2026sagnac} demonstrated
three loops over approximately $0.4$~s and interference for up to
five orbits in a smaller-area configuration. These demonstrations
perform the interference readout after the successive loops.
Implementing the present adaptive protocol would additionally
require control measurement, reinitialization, and feedforward
between switches, while preserving the same vertical oscillator.
The integration of these operations, together with their effects
on motional coherence and grid quality, remains to be assessed
in a dedicated feasibility study.

\section{Conclusion}
\label{sec:conclusion}

We have established a deterministic route to finite-energy GKP
grid-state preparation from vacuum based on indefinite causal
order. The quantum switch coherently superposes the two orders
of a parity rotation and a displacement, and control measurement
converts their interference into a conditional non-Gaussian
filter. Adaptive feedforward incorporates both control outcomes
into successive rounds, turning this elementary mechanism into
grid formation with uniform quality guarantees. Every source
history is retained and produces a finite-energy state in a
known displacement frame. For every integer dimension $d\ge2$,
six switch calls guarantee more than $12.9$~dB relative grid
squeezing in both quadratures.

Moreover, the modular-tail analysis connects this localization to the
weight outside a sufficient correction window. At
$|q_{\rm mod}|,|p_{\rm mod}|\le a_d/6$, twelve source calls
bound each marginal tail below $1\%$, while fourteen bound
the joint outside-window probability below $1\%$, uniformly
over source histories. These intrinsic state properties
characterize the prepared resource without assuming a noisy
recovery process. Exact energy expressions quantify the
photon cost of strengthening the preparation guarantees.

Nevertheless, preparing a prescribed logical state requires an additional
operation beyond stabilizer filtering. We specify a physical
circuit using an ordinary coherent bosonic probe, a nonlinear
photon-pressure interaction, heterodyne detection, and
history-dependent displacement feedback. This stage has fixed
causal order and requires no GKP ancilla. Its exact instrument
determines the corrected state and its logical and modular
properties for each complete record $(h,z)$. Averaging over
the probe outcome separately for every source history
preserves the joint stabilizer distribution and guarantees
logical-zero fidelity at least $1-E_q(h)-\eta_d(N)$.
Combined with the fourteen-call source and a suitable finite
probe budget, it provides high logical fidelity while
retaining the source's grid and joint-tail certificates.

The construction connects coherent control of causal order
to deterministic GKP grid formation, with modular quality,
logical targeting, and resource cost treated within the same
preparation framework. Lower-energy adaptive schedules,
physical implementations of coherent order control, and
bosonic correction circuits with stronger guarantees for
individual readouts are natural directions for further work.

\section{Methods}
\label{sec:methods}

In this section, we develop all the derivations needed for understanding the results discussed in
Section~\ref{sec:results}.

\subsection{Switch compilation and adaptive measurement}
\label{sec:methods_compile}
\subsubsection{Operator identity for each outcome}

The switch identity is needed at the operator level: the adaptive
protocol reuses the primitive on states changed by earlier rounds.
The parity--displacement algebra below establishes that identity
for either outcome and any input, before any vacuum-specific
quality argument is invoked.

Using $PT_j(b)=T_j(-b)P$, the switch in Eq.~\eqref{eq:switch} can be written as
\begin{equation*}
\mathbb W_j(b)=\left[|0\rangle\!\langle0|\otimes T_j(b)+|1\rangle\!\langle1|\otimes T_j(-b)\right](I_C\otimes P).
\end{equation*}
This proves Eq.~\eqref{eq:cd}. For a measured outcome $s$ and phase $\varphi$, multiply Eq.~\eqref{eq:K} on the right by $P$ and on the left by $T_j(b)$:
\begin{align}
T_j(b)K_{s,\varphi}^{(j)}(b)P
&=\frac{T_j(2b)+s e^{-\ii\varphi}I}{2}
\notag
\\
&=s e^{-\ii\varphi}\frac{I+s e^{\ii\varphi}T_j(2b)}{2}.
\label{eq:compiledfactor}
\end{align}
The first factor in the second line is a global phase. The remaining operator is Eq.~\eqref{eq:phasefactor}.

\subsubsection{Adaptive Fourier filters and completeness}
\label{sec:methods_record}

To connect the single-round filter to the chosen preparation
schedule, we include the feedback phases explicitly. Expanding the
adaptive product identifies the Fourier filter selected by each bit
string. Summing the resulting branches then establishes completeness
and supplies the probabilities used throughout the Results.

For one stabilizer, let $x_t\in\{0,1\}$ and $s_t=(-1)^{x_t}$. With the phase in Eq.~\eqref{eq:settings},
\begin{equation*}
s_t e^{\ii\varphi_t}=e^{-2\pi\ii x/2^{t+1}}
=e^{-\ii 2^{r-1-t}\theta_x}.
\end{equation*}
Expanding the product of the $r$ factors $M_{s_t,\varphi_t}(W_t)$ gives one term for every binary integer $k\in\{0,\ldots,m-1\}$. Therefore
\begin{equation*}
\prod_{t=0}^{r-1}M_{s_t,\varphi_t}(W_t)
=\frac1m\sum_{k=0}^{m-1}e^{-\ii k\theta_x}W^k,
\end{equation*}
which proves Eq.~\eqref{eq:Ax}.

The operators for one stabilizer are complete:
\begin{align*}
\sum_{x=0}^{m-1}A_x(U)^\dagger A_x(U)
&=\frac1{m^2}\sum_{k,l=0}^{m-1}U^{k-l}
\sum_x e^{-\ii(k-l)\theta_x}\\
&=I.
\end{align*}
The same result holds for $V$. Since $U$ and $V$ commute,
\begin{equation}
\sum_{x,y}B_{xy}^\dagger B_{xy}=I,
\qquad B_{xy}=A_x(U)A_y(V),
\label{eq:completeboth}
\end{equation}
so $\sum_{x,y}p_{xy}=1$. Completeness alone does not prove that each conditional output has a GKP grid. The next subsection supplies that bound.

\subsection{Uniform grid localization from vacuum}\label{sec:theorem}
\subsubsection{The vacuum joint spectral density}

Completeness accounts for all outcomes but says nothing about their
quality. The vacuum spectral density supplies the missing input:
its positive lower bound prevents a rare history from having an
arbitrarily small normalization, while its upper bound controls the
weight left outside the selected phase region.

The quality proof uses the joint spectral measure of the commuting
operators $U,V$. Its vacuum moments are
\begin{equation}
c_{jk}^{(d)}
\equiv
\langle\mathrm{vac}|U^jV^k|\mathrm{vac}\rangle
=(-1)^{djk}
 e^{-\pi d(j^2+k^2)/2},
\label{eq:vacuum_moments_result}
\end{equation}
Indeed, $U^jV^k$ is a Weyl displacement with phase $e^{-\ii\pi djk}$, and the vacuum displacement characteristic is $e^{-|\alpha|^2/2}$. The absolutely convergent Fourier series
\begin{equation}
f_d(\theta,\eta)=\frac1{(2\pi)^2}
\sum_{j,k\in\mathbb Z}c_{jk}^{(d)}e^{-\ii(j\theta+k\eta)}
\label{eq:density}
\end{equation}
is the joint probability density for the stabilizer phases in vacuum. Degeneracy of the ideal qudit fiber does not prevent this scalar spectral measure from bounding the two stabilizer moments.

Define
\begin{align}
\epsilon_d&=2\sum_{n=1}^{\infty}e^{-\pi dn^2/2},
\notag
\\
\delta_d&=(1+\epsilon_d)^2-1,
\notag
\\
R_d&=\begin{cases}
(1+\epsilon_d)/(1-\epsilon_d),&d\text{ even},\\
(1+\delta_d)/(1-\delta_d),&d\text{ odd}.
\end{cases}\label{eq:R_d_methods}
\end{align}
The nonconstant Fourier coefficients have total absolute sum $\delta_d$, so
\begin{equation}
\frac{1-\delta_d}{(2\pi)^2}\le f_d(\theta,\eta)
\le\frac{1+\delta_d}{(2\pi)^2}.
\label{eq:jointbounds}
\end{equation}
To verify strict positivity without dimensional enumeration, put
$z=e^{-\pi d/2}$. Since $n^2\ge1+3(n-1)$ for $n\ge1$,
$\epsilon_d\le2z/(1-z^3)$. For $d\ge2$,
$z\le e^{-\pi}$, giving $\delta_d<0.181$.
The real Fourier series differs from its constant term by at most
the absolute sum of the nonconstant coefficients, so its lower
bound is strictly positive at every point, including odd dimensions.
This proves positivity of the density itself, not just of its
integral or a finite set of moments. For even $d$, the Weyl sign in~\eqref{eq:vacuum_moments_result} is one, and
\begin{equation}
f_d(\theta,\eta)=g_d(\theta)g_d(\eta),\qquad
\frac{1-\epsilon_d}{2\pi}\le g_d\le\frac{1+\epsilon_d}{2\pi}.
\label{eq:evenfactor}
\end{equation}
This factorization improves the quality bound for even dimensions. It is a factorization of a joint stabilizer-phase distribution, not a tensor-product decomposition of the oscillator state into position and momentum systems.

\subsubsection{Uniform posterior concentration}

The density bounds can now be converted into a worst-history
localization estimate. The following lemma isolates that conversion:
the prior's upper-to-lower density ratio controls the posterior
defect, with the factorized vacuum prior giving the sharper even-dimensional
constant.

\begin{lemma}[Concentration of the filtered phase distribution]\label{lem:concentration}
For a prior $f$ with $L/(2\pi)^2\le f\le H/(2\pi)^2$ and $L>0$,
each Fourier-filter record has probability in $[L/m^2,H/m^2]$ and
\[
 1-\Rea(e^{-\ii\theta_x}\nu_p)\le\frac{H}{Lm},\qquad
 1-\Rea(e^{-\ii\theta_y}\nu_q)\le\frac{H}{Lm}.
\]
If the prior factorizes, each marginal uses its own one-dimensional
upper-to-lower density ratio instead.
\end{lemma}

\begin{proof}
For label $x$, define the nonnegative phase-filter intensity
\begin{equation*}
G_x(\theta)=\left|\frac1m\sum_{k=0}^{m-1}
 e^{\ii k(\theta-\theta_x)}\right|^2.
\end{equation*}
Two elementary Fourier integrals are
\begin{align}
\int_0^{2\pi}G_x(\theta)\frac{\dd\theta}{2\pi}&=\frac1m,\label{eq:Gnorm}\\
\int_0^{2\pi}[1-\cos(\theta-\theta_x)]G_x(\theta)
\frac{\dd\theta}{2\pi}&=\frac1{m^2}.
\label{eq:Gdefect}
\end{align}
The first follows from the $m$ equal diagonal terms of the finite Fourier sum. For the second, the cosine integral retains $m-1$ adjacent pairs, giving $(m-1)/m^2$. Subtracting this from $1/m$ gives $1/m^2$.

The probability and posterior spectral density of a record are
\begin{align}
p_{xy}&=\int_{[0,2\pi)^2}f_d(\theta,\eta)
 G_x(\theta)G_y(\eta)\,\dd\theta\dd\eta,
\notag
\\
f_{xy}^{\mathrm{post}}(\theta,\eta)&=
\frac{f_d(\theta,\eta)G_x(\theta)G_y(\eta)}{p_{xy}}.
\label{eq:posterior}
\end{align}
Equation~\eqref{eq:jointbounds} and~\eqref{eq:Gnorm} give
\begin{equation}
\frac{1-\delta_d}{m^2}\le p_{xy}\le\frac{1+\delta_d}{m^2}.
\label{eq:pbound}
\end{equation}
In particular, all histories are nonzero. The unnormalized expectation of $1-\cos(\theta-\theta_x)$ is at most $(1+\delta_d)/m^3$, by~\eqref{eq:Gdefect}. Dividing by the lower bound in~\eqref{eq:pbound} yields
\begin{equation}
1-\Rea\!\left(e^{-\ii\theta_x}\nu_p\right)
\le\frac{1+\delta_d}{1-\delta_d}\frac1m.
\label{eq:defectjoint}
\end{equation}
The same argument applies to the other axis.

For even $d$,~\eqref{eq:evenfactor} makes the posterior factorize. The other axis cancels in the normalized first moment, so the one-dimensional bounds on $g_d$ replace the ratio in~\eqref{eq:defectjoint} by $(1+\epsilon_d)/(1-\epsilon_d)$. This proves the concentration lemma, with the constants in
Eq.~\eqref{eq:R_d_methods} for vacuum.
\end{proof}

\subsubsection{Proof of Theorem~\ref{thm:allrecords}}
\begin{proof}
Magnitude is at least the rotated real part, which gives Eq.~\eqref{eq:Cbound_result}. Monotonicity of Eq.~\eqref{eq:relative} gives Eq.~\eqref{eq:sbound_result}.

The finite-energy assertion follows because~\eqref{eq:result_output} is a finite sum of finite displacements of vacuum. The denominator is nonzero by~\eqref{eq:pbound}. No infinite comb or infinite-depth limit is used.

Within each parity class, $R_d$ decreases with $d$, so only $d=2$
and $d=3$ need to be bounded. The geometric estimate
\begin{equation}
 \epsilon_d\le\frac{2z}{1-z^3},\qquad z=e^{-\pi d/2},
 \label{eq:epsupper}
\end{equation}
gives $R_2<1.190$ and $R_3<1.076$, hence $R_d<1.190$ for every
allowed dimension. The accompanying verifier certifies these
inequalities using rational enclosures of the exponential, without
a finite enumeration of dimensions. Substituting the uniform bound
and $m=8$ proves the stated $12.9$~dB guarantee.

\end{proof}
Theorem~\ref{thm:allrecords} is a uniform finite-record statement. It is stronger than a favorable average and different from almost-sure convergence after an unbounded number of repetitions. Its assumptions are ideal gates, ideal adaptive binary readout, the stated Gaussian corrections, and vacuum input. Completeness remains valid for other inputs, but the vacuum-specific quality proof must not be transferred to them without a new spectral-density bound.

\subsubsection{Sufficient depth for a squeezing target}
For a desired value $s_*$, set
\[
C_*(s_*)=\exp[-\pi10^{-s_*/10}].
\]
Solving $1-R_d/2^r\ge C_*(s_*)$ gives the sufficient choice
\begin{equation*}
r\ge\left\lceil\log_2\!\left(\frac{R_d}{1-C_*(s_*)}\right)\right\rceil .
\end{equation*}
Taking the larger of this value and one covers the binary construction.
A dimension-uniform upper bound on $R_d$ gives a uniform design rule.
This is a sufficient depth for the stated protocol, not a lower bound
on arbitrary GKP preparation circuits.

The first-moment statement also controls the joint modular-phase tails. If $\operatorname{dist}_{2\pi}$ is wrapped distance, then for $0<\alpha\le\pi$,
\begin{align*}
\Pr_{xy}\{\operatorname{dist}_{2\pi}(\theta,\theta_x)\ge\alpha\}
&\le\min\!\left\{1,\frac{R_d}{m(1-\cos\alpha)}\right\}.
\end{align*}
This follows by applying the nonnegative observable $1-\cos(\theta-\theta_x)$ to the posterior. A union bound gives the sum of the two axis bounds for the joint outside-window event. This is an intrinsic spectral-concentration statement. It neither gives a logical error probability nor assumes Gaussian tails.
At $\alpha=\pi/3$ this first-moment estimate is $2R_d/m$, which remains above the $1\%$ target at the twelve-call depth.
The separate proof below uses the full Fourier-filter intensity to certify
both tails below $1\%$ at the same depth.

\subsection{Conditional states, resource costs, and Wigner evaluation}\label{sec:states}
\subsubsection{Finite sums for the actual conditional state}
The finite Fourier filters can be evaluated directly through the
vacuum moments in Eq.~\eqref{eq:vacuum_moments_result}. Introduce
\begin{equation*}
w_{jk}=\frac{(m-|j|)(m-|k|)}{m^4},
\qquad -m<j,k<m.
\end{equation*}
Then
\begin{align}
p_{xy}
&=\sum_{j,k=-(m-1)}^{m-1}
 w_{jk}e^{-\ii(j\theta_x+k\theta_y)}c_{jk}^{(d)},
\label{eq:pfinite_results}\\
p_{xy}\nu_p(x,y)
&=\sum_{j,k=-(m-1)}^{m-1}
 w_{jk}e^{-\ii(j\theta_x+k\theta_y)}c_{j+1,k}^{(d)},
\label{eq:nup_results}\\
p_{xy}\nu_q(x,y)
&=\sum_{j,k=-(m-1)}^{m-1}
 w_{jk}e^{-\ii(j\theta_x+k\theta_y)}c_{j,k+1}^{(d)}.
\label{eq:nuq_results}
\end{align}
For a difference $j=n-n'$, exactly $m-|j|$ ordered pairs occur, and
the second axis contributes $m-|k|$. Grouping those pairs in the norm
of Eq.~\eqref{eq:result_output} gives Eq.~\eqref{eq:pfinite_results}.
Inserting $U$ or $V$ increments the corresponding vacuum-moment
index, proving Eqs.~\eqref{eq:nup_results}--\eqref{eq:nuq_results}.
The expressions retain the odd-dimensional Weyl sign and need no
oscillator cutoff.

The coordinate wavefunction is particularly transparent:
\begin{align}
\widetilde\psi_{xy}(q)&=F_x(q)H_y(q),\notag\\
F_x(q)&=\frac1m\sum_{n=0}^{m-1}
 e^{-\ii n\theta_x}\phi_{1/2}(q-n\ell_d),\nonumber\\
H_y(q)&=\frac1m\sum_{k=0}^{m-1}
 e^{\ii k(\ell_d q-\theta_y)},\qquad
\phi_{1/2}(q)=\pi^{-1/4}e^{-q^2/2}.
\label{eq:wave}
\end{align}
The integer stabilizer displacement ensures $e^{-\ii kn\ell_d^2}=1$, so the translated-coordinate expression is valid at all integer dimensions. The first factor forms a finite translated Gaussian comb with record-dependent phases, while the second resolves position modulo the lattice. Their product, not a fitted grid ansatz, is used in all subsequent calculations.

\subsubsection{Displacement alignment and the retained classical record}
The correction in Eq.~\eqref{eq:frame_result} follows directly
from the transformation of the two stabilizer moments. A real displacement $(u,v)$ transforms the stabilizers as
\begin{equation*}
\nu_p\mapsto e^{-\ii\ell_d v}\nu_p,
\qquad \nu_q\mapsto e^{\ii\ell_d u}\nu_q.
\end{equation*}
Thus~\eqref{eq:frame_result} makes both expectations positive without changing either magnitude. The phase values are computed from the known conditional state and stored in a classical lookup table without measuring the prepared oscillator. Alternatively, the reference phase values $\theta_x,\theta_y$ supply a simpler correction whose positive real parts obey the same bound used to prove Eq.~\eqref{eq:Cbound_result}. The displacement-frame concept has established GKP precedents \cite{terhal}.

Keeping $h$ with the output specifies its conditional state and
displacement frame. Let $\bar\rho^{\rm phase}$ denote the mixture
after phase correction and discarding the record. With $S_p=U$ and
$S_q=V$, linearity gives
\[
 \Tr(\bar\rho^{\rm phase}S_j)
 =\sum_h p_h C_j(h)\ge1-R_d/m.
\]
The aligned mixture therefore retains the stabilizer guarantee,
although it need not be pure. Forgetting the record before aligning
its frame has no such implication.

\subsubsection{Energy and displacement corrections}
For an independent state representation, put
\begin{align*}
\alpha_{nk}&=\frac{\ell_d(n+\ii k)}{\sqrt2},\\
a_{nk}^{(xy)}&=\frac{(-1)^{dnk}}{m^2}
 e^{-\ii(n\theta_x+k\theta_y)}.
\end{align*}
Substituting these coefficients gives the coherent-state expansion in Eq.~\eqref{eq:result_coherent_output}. The Weyl phase is essential at odd $d$. Enumerate the pairs by a single index, and define
\begin{equation*}
G_{ab}=\langle\alpha_a|\alpha_b\rangle
=e^{-(|\alpha_a|^2+|\alpha_b|^2)/2+\alpha_a^*\alpha_b}.
\end{equation*}
For the coefficient vector $\mathbf a$, the exact probability and moments are
\begin{align*}
p_{xy}&=\mathbf a^\dagger G\mathbf a,\\
\langle\hat a\rangle&=p_{xy}^{-1}\sum_{a,b}a_a^*a_b\alpha_bG_{ab},
\\
\bar n_0&=p_{xy}^{-1}\sum_{a,b}a_a^*a_b\alpha_a^*\alpha_bG_{ab}.
\end{align*}
These expressions retain coherent cross terms and every conditional first moment. In particular, the geometric center of the displacement array need not equal the exact conditional mean.

The coherent-state expansion also gives an independent stabilizer
check through
\begin{equation*}
 \langle\alpha_a|D(\beta)|\alpha_b\rangle
 =e^{(\beta\alpha_b^*-\beta^*\alpha_b)/2}
   \langle\alpha_a|\alpha_b+\beta\rangle.
\end{equation*}
Direct coordinate integration of the same wavefunction checks the
photon number using
\begin{equation*}
 \bar n_0=
 \frac{\int[q^2|\widetilde\psi(q)|^2+
                 |\partial_q\widetilde\psi(q)|^2]\,\dd q}
      {2p_{xy}}-\frac12.
\end{equation*}
Gaussian decay makes integration by parts valid. These independent
evaluations retain the coherent cross terms and the conditional means.

The reported energies use an explicit two-stage centering convention. Let
\begin{equation*}
c=\frac{(m-1)\ell_d}{2}.
\end{equation*}
First translate by $(-c,-c)$. Its resulting stabilizer moments are
\begin{equation*}
\nu_p^{c}=e^{\ii\ell_d c}\nu_p,
\qquad\nu_q^{c}=e^{-\ii\ell_d c}\nu_q.
\end{equation*}
Then use the principal arguments of these moments to align their phases. The total displacement is
\begin{equation}
u=-c-\frac{\arg\nu_q^{c}}{\ell_d},\qquad
v=-c+\frac{\arg\nu_p^{c}}{\ell_d}.
\label{eq:centering}
\end{equation}
The symbol $u$ in~\eqref{eq:centering} is a real position displacement, distinct from the moment $\nu_p$. This convention applies also when centering is not an integer logical translation and includes the subsequent phase correction. It is specified rather than optimized.

Using $\langle q\rangle=\sqrt2\Rea\langle\hat a\rangle$ and $\langle p\rangle=\sqrt2\Ima\langle\hat a\rangle$, the final photon number is
\begin{equation}
\bar n_{xy}=\bar n_0+u\langle q\rangle+v\langle p\rangle
+\frac{u^2+v^2}{2}.
\label{eq:energycorrected}
\end{equation}
We report both $\sum_{xy}p_{xy}\bar n_{xy}$ and $\max_{xy}\bar n_{xy}$. The latter is the largest \emph{mean} energy among histories, not a hard cutoff on the oscillator photon-number distribution.

\subsubsection{Switch count and displacement-strength accounting}
Every record uses exactly $2r$ switches. In the uncompiled description,~\eqref{eq:compiledfactor} additionally uses $2r$ parity operations and $2r$ unconditional translations, followed by the final output displacement. The control is prepared and read out $2r$ times. There are no discarded source attempts.

The largest translation and the sum of squared switch amplitudes are
\begin{equation*}
b_{\max}=\frac{m\ell_d}{4},\qquad
\sum_{\text{both axes},t}b_t^2=\frac{\ell_d^2(m^2-1)}6.
\end{equation*}
The second identity is the geometric sum of squared dyadic powers and gives a dimensionless displacement-strength budget. In electromagnetic coherent-amplitude units $T_q(b)=D(b/\sqrt2)$ and $T_p(b)=D(\ii b/\sqrt2)$, the corresponding squared-amplitude sum is half this value.

The exact ensemble identity in Eq.~\eqref{eq:tail_exact_energy}
accounts for the depth and dimension dependence of the source energy. Its proof accompanies the tail analysis below. The final frame
contribution is evaluated separately through
Eq.~\eqref{eq:energycorrected}.

\subsubsection{Wigner representation of the actual outputs}
We use
\begin{equation}
W_{xy}(q,p)=\frac1\pi\int_{\mathbb R}
 e^{-2\ii pt}\psi_{xy}(q+t)\psi_{xy}^*(q-t)\,\dd t.
\label{eq:Wdefinition}
\end{equation}
This convention has $W_\vac=e^{-q^2-p^2}/\pi$ and $\iint W\,\dd q\dd p=1$. The finite midpoint sum below follows from Eq.~\eqref{eq:wave}. A displacement $(u,v)$ gives $W^{\mathrm{out}}(q,p)=W_{xy}(q-u,p-v)$. All figures use the actual branch-dependent displacement~\eqref{eq:centering}, not a fitted Gaussian-comb reference.

The two-dimensional maps display $\pi W$ on the same signed absolute scale. Their axes use the common physical variables $q/\sqrt\pi,p/\sqrt\pi$, not a dimension-dependent rescaling chosen to make different lattices appear identical. A magnified window is not renormalized. Positive and negative interference structures can differ between histories even when their stabilizer magnitudes are similarly large.

For the phase-modulated Gaussian component
\begin{equation*}
\chi_{nk}(q)=e^{\ii k\ell_dq}\phi_{1/2}(q-n\ell_d),
\end{equation*}
introduce, for two components $(n,k)$ and $(n',k')$,
\begin{align*}
Q&=\frac{(n+n')\ell_d}{2},&P_c&=\frac{(k+k')\ell_d}{2},\\
\Delta Q&=(n-n')\ell_d,&\Delta P&=(k-k')\ell_d.
\end{align*}
Their unnormalized cross-Wigner function is
\begin{equation}
W_{nk,n'k'}(q,p)=\frac1\pi
 e^{-(q-Q)^2-(p-P_c)^2}
 e^{\ii[\Delta Pq-\Delta Q(p-P_c)]}.
\label{eq:crossW}
\end{equation}
To derive it, the Gaussian product in~\eqref{eq:Wdefinition} is proportional to $e^{-(q-Q)^2-(t-\Delta Q/2)^2}$. The integral of $e^{2\ii(P_c-p)t}$ against its second factor gives $\sqrt\pi e^{-(p-P_c)^2}e^{-\ii\Delta Q(p-P_c)}$. The source normalizations cancel the $\sqrt\pi$, proving~\eqref{eq:crossW}.

Let $s=n+n'$ and define the real finite angular polynomial
\begin{equation*}
D_s(z)=\sum_{n=\max(0,s-m+1)}^{\min(m-1,s)}
 e^{-\ii(2n-s)z},\qquad 0\le s\le2m-2.
\end{equation*}
The summation range is symmetric in the differences, so $D_s$ is real. With $E_s(q)=e^{-(q-s\ell_d/2)^2}$, group the kernel in Eq.~\eqref{eq:crossW} with its source coefficients to obtain
\begin{align*}
W_{xy}(q,p)=\frac1{\pi m^4p_{xy}}
\sum_{s,t=0}^{2m-2}&(-1)^{dst}E_s(q)E_t(p)\\
&\times D_s(\ell_dp+\theta_x)
 D_t(\ell_dq-\theta_y).
\end{align*}
The sign reduces because $n-n'$ and $s=n+n'$ have the same parity. This is a sum of $(2m-1)^2$ separable products on a Cartesian grid. For $m=8$, it uses 225 products rather than directly evaluating 4096 cross terms at every point.

Integrating~\eqref{eq:crossW} first in $p$ and then in $q$ gives the overlap of its two Gaussian components. Summing their coefficients therefore recovers $p_{xy}$, proving
\begin{equation*}
\iint W_{xy}(q,p)\,\dd q\dd p=1.
\end{equation*}
The Fourier delta function in~\eqref{eq:Wdefinition} gives
\begin{align*}
\int W_{xy}(q,p)\,\dd p&=|\psi_{xy}(q)|^2,\\
\int W_{xy}(q,p)\,\dd q&=|\widehat\psi_{xy}(p)|^2.
\end{align*}
The same definition gives the Hilbert--Schmidt identity
\begin{equation*}
2\pi\iint W_{\rho}(q,p)W_{\sigma}(q,p)\,\dd q\dd p
=\Tr(\rho\sigma).
\end{equation*}
For the pure conditional outputs this yields $2\pi\iint W^2=1$.
Together with the marginals, it supplies a check of the plotted
distribution independently of its visual grid structure.

The ordinary second moments and stabilizers also follow directly:
\begin{align*}
\bar n&=\tfrac12\left[\iint(q^2+p^2)W(q,p)\,\dd q\dd p-1\right],\\
\nu_p&=\iint e^{-\ii\ell_dp}W(q,p)\,\dd q\dd p,\\
\nu_q&=\iint e^{\ii\ell_dq}W(q,p)\,\dd q\dd p.
\end{align*}
These identities concern the full state. Cropping a plot does not redefine either its normalization or its squeezing.

\subsection{Proof of the uniform modular-tail bounds}
\label{sec:methods_tails}

\subsubsection{Exact tail integrals of the finite Fourier filter}
The posterior in Eq.~\eqref{eq:posterior} applies at every finite
$m=2^r$. Put
\begin{align*}
 \mathcal K_m(t)
 &=\frac1m\left|\sum_{k=0}^{m-1}e^{\ii kt}\right|^2
 =\sum_{|k|<m}\left(1-\frac{|k|}{m}\right)e^{\ii kt},
 \\
 G_x(\theta)&=\frac1m\mathcal K_m(\theta-\theta_x).
\end{align*}
The normalized Fej\'er kernel $\mathcal K_m$ is nonnegative and has
unit average on the circle. Define two real integrals
\begin{align*}
 \mathcal T_m(\alpha)&=
 \int_{\alpha<|t|\le\pi}\mathcal K_m(t)\frac{\dd t}{2\pi},
 \\
 \mathcal C_m(\alpha)&=
 \int_{\alpha<|t|\le\pi}\mathcal K_m(t)\cos t\frac{\dd t}{2\pi}.
\end{align*}
Integrating the finite series gives
\begin{equation}
 \mathcal T_m(\alpha)=1-\frac\alpha\pi
 -\frac2\pi\sum_{k=1}^{m-1}
 \left(1-\frac{k}{m}\right)\frac{\sin(k\alpha)}{k}.
 \label{eq:tail_T_finite}
\end{equation}
Moreover,
$(1-\cos t)\mathcal K_m(t)=[1-\cos(mt)]/m$, and hence
\begin{equation}
 \mathcal C_m(\alpha)=\mathcal T_m(\alpha)
 -\frac1m\left[1-\frac\alpha\pi+
 \frac{\sin(m\alpha)}{\pi m}\right].
 \label{eq:tail_C_finite}
\end{equation}
These identities include the complete sidelobe profile without a
Gaussian-tail approximation.

\subsubsection{Even-dimensional vacuum prior}
For even $d$, Eq.~\eqref{eq:evenfactor} factorizes the joint prior.
Write $z_d=e^{-\pi d/2}$ and
\begin{equation*}
 h_d(\theta)=2\pi g_d(\theta)
 =1+2\sum_{n\ge1}z_d^{n^2}\cos(n\theta).
\end{equation*}
The second-axis normalization cancels from the first marginal.
After the periodic change of variable $t=\theta-\theta_x$,
\begin{equation*}
 E_p^{(\alpha)}(h)=
 \frac{\displaystyle\int_{\alpha<|t|\le\pi}
 \mathcal K_m(t)h_d(t+\theta_x)\,\frac{\dd t}{2\pi}}
 {\displaystyle\int_{-\pi}^{\pi}
 \mathcal K_m(t)h_d(t+\theta_x)\,\frac{\dd t}{2\pi}}.
\end{equation*}
Sine terms integrate to zero by symmetry. The first prior harmonic
contributes $2z_d\mathcal C_m\cos\theta_x$ to the numerator and
$2z_d(1-1/m)\cos\theta_x$ to the denominator. For the remaining
harmonics,
\begin{align*}
 \left|\int_{\alpha<|t|\le\pi}\mathcal K_m(t)\cos(nt)
 \frac{\dd t}{2\pi}\right|&\le\mathcal T_m(\alpha),\\
 \int_{-\pi}^{\pi}\mathcal K_m(t)\cos(nt)\frac{\dd t}{2\pi}
 &=\left(1-\frac nm\right)_+.
\end{align*}
Since $n^2\ge4+5(n-2)$ for $n\ge2$, and $z_d\le z=e^{-\pi}$,
\begin{equation*}
 2\sum_{n\ge2}z_d^{n^2}\le e_*\equiv\frac{2z^4}{1-z^5}.
\end{equation*}
The denominator below is positive. Uniformly over all even $d\ge2$
and every label $x,y$,
\begin{equation}
 E_p^{(\alpha)}(h),E_q^{(\alpha)}(h)\le
 B_m^{\mathrm{even}}(\alpha)
 \equiv
 \frac{(1+e_*)\mathcal T_m(\alpha)+2z|\mathcal C_m(\alpha)|}
 {1-2z(1-1/m)-e_*}.
 \label{eq:tail_even_bound}
\end{equation}
Keeping the first harmonic explicitly is useful. The coarser ratio
$R_2\mathcal T_{64}(\pi/3)$ slightly exceeds the one-percent
target. Equation~\eqref{eq:tail_even_bound} removes this looseness.

\subsubsection{Odd dimensions and the joint density}
For odd $d$, retain the joint vacuum density in Eq.~\eqref{eq:density},
including the Weyl sign $(-1)^{djk}$. Using
Eq.~\eqref{eq:jointbounds}, the numerator of a marginal tail is at
most $(1+\delta_d)\mathcal T_m(\alpha)/m^2$, while its normalization
is at least $(1-\delta_d)/m^2$. Therefore
\begin{equation}
 E_p^{(\alpha)}(h),E_q^{(\alpha)}(h)
 \le R_d\mathcal T_m(\alpha)
 \le R_3\mathcal T_m(\alpha)
 <1.076\mathcal T_m(\alpha).
 \label{eq:tail_odd_bound}
\end{equation}
The last inequality follows from Eq.~\eqref{eq:epsupper} at $d=3$.
This argument does not factorize the odd-dimensional posterior.
It applies independently of the second-axis outcome or its
conditional probability.

\subsubsection{Certification of the one-percent operating points}
At $\alpha=\pi/3$, let $\sigma_k$ be the periodic sequence with
$(\sigma_0,\ldots,\sigma_5)=(0,1,1,0,-1,-1)$ and define the rational
number
\begin{equation*}
 A_m^{\mathrm{tail}}=
 \sum_{k=1}^{m-1}\left(1-\frac{k}{m}\right)\frac{\sigma_k}{k}.
\end{equation*}
Then Eqs.~\eqref{eq:tail_T_finite} and~\eqref{eq:tail_C_finite} become
\begin{align*}
 \mathcal T_m&=\frac23-\frac{\sqrt3}{\pi}A_m^{\mathrm{tail}},
 \\
 \mathcal C_m&=\frac23-\frac{2}{3m}
 -\frac{\sqrt3}{\pi}\left(A_m^{\mathrm{tail}}+
 \frac{\sigma_m}{2m^2}\right).
\end{align*}
All unmarked $\mathcal T_m,\mathcal C_m$ in this paragraph use
$\alpha=\pi/3$. Define
\begin{equation*}
 B_m=\max\{B_m^{\mathrm{even}}(\pi/3),\,1.076\mathcal T_m\}.
\end{equation*}
Evaluating the finite rational sums with outward enclosures for
$\pi$, $\sqrt3$, and the exponential gives
\begin{equation}
 B_{64}<0.95\%,\qquad B_{128}<0.485\%.
 \label{eq:tail_certified_constants}
\end{equation}
The supplied exact-arithmetic verifier retains the intermediate
scalar enclosures and checks positivity of every denominator.
The rounded bounds here are conservative upper bounds.

Combining Eqs.~\eqref{eq:tail_even_bound}, \eqref{eq:tail_odd_bound},
and~\eqref{eq:tail_certified_constants} proves the tail part of
Theorem~\ref{thm:one_percent_tails}. Positive record probability and
finite energy follow from Eq.~\eqref{eq:pbound} and the finite
coherent-state expansion. Equation~\eqref{eq:completeboth} then gives
unit acceptance. Applying the union bound to the two commuting modular
events gives $E_{\cup}(h)\le2B_{128}<0.97\%$, proving
Eq.~\eqref{eq:tail_14call_union} without an independence assumption.

\subsubsection{Centered reference phase frame and exact ensemble energy}
\label{sec:methods_tail_energy}
Let $c=(m-1)\ell_d/2$ and introduce the reference phases after geometric centering
\begin{equation}
 \gamma_p=\operatorname{wrap}(\theta_x+\ell_dc),\qquad
 \gamma_q=\operatorname{wrap}(\theta_y-\ell_dc).
 \label{eq:tail_centered_phases}
\end{equation}
The total displacement used in Table~\ref{tab:tail_depth} and
Fig.~\ref{fig:energy_record_kpis} is
\begin{equation*}
 u_{\mathrm{bin}}=-c-\gamma_q/\ell_d,\qquad
 v_{\mathrm{bin}}=-c+\gamma_p/\ell_d.
\end{equation*}
It has the same action on both stabilizer phases as
Eq.~\eqref{eq:tail_binframe}: their difference is an integer multiple
of $a_d$ in each coordinate. Thus the tail theorem applies to this
centered output as well. The general corrected-energy formula
\eqref{eq:energycorrected} includes the displacement cross terms.

To establish Eq.~\eqref{eq:tail_exact_energy}, sum over the
Fourier outcomes before the final record-dependent correction.
Orthogonality of the discrete Fourier phases gives
\begin{equation*}
 \sum_{x,y}B_{xy}\rho B_{xy}^{\dagger}
 =\frac1{m^2}\sum_{n,k=0}^{m-1}
 U^nV^k\rho V^{-k}U^{-n}.
\end{equation*}
After geometric centering, the two displacement coordinates are
$\ell_d[n-(m-1)/2]$ and $\ell_d[k-(m-1)/2]$. Their means vanish and
their variances each equal $\ell_d^2(m^2-1)/12$. Since
$\hat n=(\hat q^2+\hat p^2-1)/2$, the mean input-displacement cross
terms vanish on averaging, giving
\begin{equation*}
 \bar n_{\mathrm{cent}}-\bar n_{\mathrm{in}}
 =\frac12\left[2\frac{\ell_d^2(m^2-1)}{12}\right]
 =\frac{\pi d(m^2-1)}6.
\end{equation*}
This proves the exact ensemble identity for any finite-energy input.
It describes the averaged output at the stated stage and does not
replace each conditional coherent state by an incoherent mixture.

\subsubsection{Independent qubit numerical evaluation}
For $d=2$, put $t_n=m-|n|$ for $|n|<m$ and
\begin{equation*}
 Z_x=\sum_{|n|<m}t_ne^{-\ii n\theta_x}e^{-\pi n^2},\qquad
 p_x=Z_x/m^2.
\end{equation*}
The two-axis probabilities factorize as $p_{xy}=p_xp_y$. For any
chosen phase center $\gamma$, integrating the finite filter against
the vacuum prior gives
\begin{align}
 E_x(\gamma)
 &=\frac1{Z_x}\sum_{|n|<m}\sum_{j\in\mathbb Z}
 t_ne^{-\ii n\theta_x}e^{-\pi j^2}
 e^{\ii(n-j)\gamma}H_{n-j},\label{eq:tail_numerical_integral}\\
 H_k&=\begin{cases}
 2/3,&k=0,\\
 -\sin(k\pi/3)/(\pi k),&k\ne0.
 \end{cases}\nonumber
\end{align}
Using $\gamma=\theta_x$ gives the reference phase convention. Using the argument
of the complex stabilizer moment gives the moment-phase convention.
The sum over filter indices $n$ is complete. Truncating only the prior
sum to $|j|\le J$ contributes at most
\begin{equation*}
 \frac{2e^{-\pi(J+1)^2}}
 {(1-e^{-\pi(2J+3)})(1-\epsilon_2)}
\end{equation*}
to a normalized tail. The choice $J=6$ makes this series-truncation error negligible
at the displayed precision. Floating-point roundoff is assessed
separately in the numerical reports.

\subsubsection{Tolerance sweeps and conditional-energy statistics}
\label{sec:methods_new_kpis}
For the tolerance curves in Fig.~\ref{fig:tail_tolerance}, use
Eq.~\eqref{eq:tail_numerical_integral} with $\gamma=\theta_x$ and replace
the fixed-window coefficients by
\begin{equation*}
 H_k(\epsilon)=
 \begin{cases}
 1-\epsilon/\pi,&k=0,\\
 -\sin(k\epsilon)/(\pi k),&k\ne0.
 \end{cases}
\end{equation*}
The qubit factorization gives
$P_{\mathrm{av}}(\epsilon)=\sum_xp_xE_x^{(\epsilon)}(\theta_x)$ and
$P_{\max}(\epsilon)=\max_xE_x^{(\epsilon)}(\theta_x)$.
The same prior truncation $J=6$ and remainder bound apply throughout
the plotted interval.

The energy statistics in Fig.~\ref{fig:energy_record_kpis} can be
evaluated for every record using complete finite difference sums.
For $|j|,|k|<m$, define
\begin{align*}
 t_j&=m-|j|,\qquad
 L_j=\frac{t_j^2-1}{12}-\frac{j^2}{4},\\
 W_{jk}^{xy}
 &=t_jt_kc_{jk}^{(d)}e^{-\ii(j\theta_x+k\theta_y)},\\
 Z_{xy}&=\sum_{j,k}W_{jk}^{xy},
\end{align*}
where $c_{jk}^{(d)}$ is the joint vacuum moment in
Eq.~\eqref{eq:vacuum_moments_result}. Then $p_{xy}=Z_{xy}/m^4$ and, after
geometric centering,
\begin{equation*}
 J_p=\frac{\sum_{j,k}jW_{jk}^{xy}}{Z_{xy}},\qquad
 J_q=\frac{\sum_{j,k}kW_{jk}^{xy}}{Z_{xy}}.
\end{equation*}
\begin{equation}
 \bar n_{xy}^{c}
 =\frac{\ell_d^2}{2Z_{xy}}
   \sum_{j,k}W_{jk}^{xy}(L_j+L_k).
 \label{eq:energy_centered_finite}
\end{equation}
\begin{equation*}
 \langle\hat q\rangle_c=-\frac{\ell_d}{2}\Ima J_q,\qquad
 \langle\hat p\rangle_c=\frac{\ell_d}{2}\Ima J_p.
\end{equation*}
Here $Z_{xy}$ is real and positive, and $J_p,J_q$ are purely imaginary.
At a fixed index difference $j$, the allowed pairs have centered
midpoint variance $(t_j^2-1)/12$, and their mean centered index product
is $L_j$. This gives the energy sum in
Eq.~\eqref{eq:energy_centered_finite}.

With the centered phases in Eq.~\eqref{eq:tail_centered_phases}, the
final conditional mean is
\begin{align*}
 \bar n_{xy}^{\mathrm{bin}}
 ={}&\bar n_{xy}^{c}
 +\frac{\gamma_p\Ima J_p+\gamma_q\Ima J_q}{2}\\
 &+\frac{\gamma_p^2+\gamma_q^2}{2\ell_d^2}.
\end{align*}
Thus both displacement cross terms are retained. In particular,
$\ell_dc=\pi d(m-1)$ must be included in the centered phases:
it contributes a $\pi$ shift for odd $d$ and even $m$.
The factor $(-1)^{djk}$ in $c_{jk}^{(d)}$ is retained for all dimensions.
Folding the finite coefficients modulo $m$ and applying a two-dimensional
discrete Fourier transform evaluates all $m^2$ records without a
Fock-space cutoff or sampling. Comparison with the independent
coherent-state calculation checks the energy. The numerical report gives the residuals.
The resulting probability-weighted variance is
Eq.~\eqref{eq:energy_kpi_dispersion}.

\subsection{Logical decoder, fiber structure, and correction limits}
\label{sec:logical_methods}
For fixed $s,j$, Fourier orthogonality on $t\in[-a/2,a/2)$ gives
\[
 \int_{-a/2}^{a/2}|(\mathcal Z\psi)_j(s,t)|^2\,\dd t
 =\sum_{n\in\mathbb Z}|\psi(s+aj+\ell n)|^2.
\]
The intervals indexed by $j,n$ partition the real position axis as
$s$ runs through its cell, proving isometry. Fourier inversion gives
surjectivity. Translation by $\ell$ and modulation by $\ell$ give
\[
 \mathcal ZU\psi=e^{-\ii\ell t}\mathcal Z\psi,
 \qquad \mathcal ZV\psi=e^{\ii\ell s}\mathcal Z\psi.
\]
The inverse transform of a fixed syndrome fiber has peaks at
$s+aj+\ell n$, with phases $e^{\ii t(aj+\ell n)}$.
Up to a common phase these are $T_p(t)T_q(s)$ applied to the ideal
logical comb. This fixes the interpretation of the partial trace
as the declared ideal syndrome decoder. No normalizable ideal comb
is used as the actual prepared input or output.

Applying a polynomial in $U,V$ multiplies every logical component
by the same scalar polynomial in their two eigenvalues. This proves
Eq.~\eqref{eq:logical_density}, and holds for any input pure fiber.
For $F=T_q(u)T_p(v)$, direct substitution yields
\begin{align}
 (\mathcal ZF\widetilde\psi_{xy})_j(s,t)
 ={}&e^{\ii v(s-u)}b_{xy}(s-u,t-v)\nonumber\\
 &\times v_j(s-u,t-v).
 \label{eq:logical_frame_fiber}
\end{align}
The functions on the right are evaluated on the full real plane,
before restriction to $\mathcal C$. Wrapping the arguments without
the associated logical transformation would give a different decoder.

To prove strict positive definiteness, suppose a nonzero vector
$c\in\mathbb C^d$ were in the kernel of the decoded density matrix.
Its quadratic form is an integral of
$|b(s-u,t-v)|^2|\sum_jc_j^*v_j(s-u,t-v)|^2$.
A nonzero finite trigonometric polynomial is nonzero on an open
subset of the cell. The Gaussian Zak sums are real analytic there,
and hence $\sum_jc_j^*v_j(s,t)$ must vanish identically on
$\mathbb R^2$. Set $t=0$. Poisson summation gives
\begin{equation*}
 v_j(s,0)=K\sum_{k\in\mathbb Z}
 e^{-2\pi^2k^2/\ell^2}
 e^{2\pi\ii k(s+aj)/\ell},\quad K>0.
\end{equation*}
Every Fourier coefficient is nonzero. Thus
$\sum_jc_j^*e^{2\pi\ii kj/d}=0$ for $k=0,\ldots,d-1$.
Invertibility of the discrete Fourier transform forces $c=0$, a
contradiction. The same argument applies after any displacement,
because Eq.~\eqref{eq:logical_frame_fiber} only translates the
arguments and multiplies all components by a common scalar.
This proves Proposition~\ref{prop:logical_fiber}.

Equation~\eqref{eq:logical_unitary_bound} follows from invariance of the
spectrum under unitary conjugation and the spectral theorem.
For a pure target, the Rayleigh quotient is at most
$\lambda_{\max}$. Rotating a top eigenvector onto the target achieves
it. Logical Cliffords form a more restricted class. For qubits they
permute and sign-change Pauli axes, so their best target overlap is
$(1+\max\{|r_x|,|r_y|,|r_z|\})/2$.
These arguments apply to operations represented by $W_h\otimes I$
in the fixed subsystem decomposition. A physical Gaussian gate may
also couple or transform the syndrome, so the logical-unitary
argument must not be applied to all Gaussian gates without proof.

The supplied computation evaluates Eq.~\eqref{eq:logical_frame_fiber}
for every history, using tensor Gauss--Legendre quadrature with
$64$ and $128$ nodes per modular variable and vacuum Zak sums
$n=-16,\ldots,16$. For the six-switch states and $d=2,\ldots,8$,
every omitted Gaussian argument has magnitude greater than $20$, so
the rapidly decreasing Gaussian tails control this truncation.
Quadrature refinement and comparison with the independent finite-sum
history probabilities verify convergence and normalization. The
matrices are Hermitian and positive within floating-point accuracy.
The data include the full residuals. These checks support the
numerical characterization and remain distinct from the analytic
rank argument and exact-arithmetic certificates.

\subsection{Bosonic instrument and complete-history analysis}
\label{sec:bosonic_methods}
\subsubsection{Kraus density, completeness, and the full logical matrix}
The coherent-state overlap
$\langle z|\alpha\rangle=
e^{-(|z|^2+|\alpha|^2)/2+z^*\alpha}$ gives
Eq.~\eqref{eq:bosonic_kraus} directly from
$K_z=\langle z|U_{SB}|\beta\rangle/\sqrt\pi$.
Heterodyne completeness proves $\int K_z^\dagger K_z\dd^2z=I$.
Moreover, for each fixed finite $z$,
\begin{equation}
 K_z^\dagger K_z\ge
 \pi^{-1}e^{-(|z|+\beta)^2}I,
 \label{eq:bosonic_positive_density}
\end{equation}
so no normalized input has zero readout density there.

Define the fiber multiplier
\begin{equation*}
 \kappa_j(s,z)=\frac{e^{-(|z|^2+N)/2}}{\sqrt\pi}
 e^{\beta z^*e^{\ii(as+2\pi j/d)}}.
\end{equation*}
It has squared modulus $\Lambda_j$. The Zak action of the correction
is $T_q(-ar)=e^{\ii art}\bar X^{-r}$, including residue wraparound.
For a pure source, its normalized output fiber is therefore
\begin{equation*}
 g^{\rm out}_{h,z,j}(s,t)=
 \frac{e^{\ii art}\kappa_{j+r}(s,z)g_{h,j+r}(s,t)}{\sqrt{p_h(z)}},
 \quad r=r_h(z),
\end{equation*}
with indices modulo $d$. In particular,
\begin{align}
 [\rho^L_{h,z}]_{jk}=\frac{1}{p_h(z)}
 \int_{\mathcal C}&\kappa_{j+r}(s,z)\kappa_{k+r}(s,z)^*
 \nonumber\\[-2mm]
 &\times g_{h,j+r}(s,t)g_{h,k+r}(s,t)^*\,\dd s\dd t.
 \label{eq:bosonic_logical_matrix}
\end{align}
For a mixed source replace the product of fibers by the corresponding
diagonal-in-syndrome matrix kernel of $\mathcal Z\rho_h\mathcal Z^\dagger$.
The zero diagonal entry proves the posterior rule and its pointwise
optimality among the $d$ residue shifts. Taking the trace over the
logical index proves Eq.~\eqref{eq:bosonic_conditional_gauge}.
For the decoupling bound, let $|\Psi\rangle_{LGR}$ purify
$\Omega_{h,z}$ and put $P_0=|0\rangle\langle0|_L\otimes I_{GR}$.
Its projection has squared norm $F_{0|h,z}>0$, so
\[
 |\widetilde\Psi\rangle=\frac{P_0|\Psi\rangle}{\sqrt{F_{0|h,z}}}
\]
is normalized and has squared overlap $F_{0|h,z}$ with
$|\Psi\rangle$. Tracing out $R$ gives
$|0\rangle\langle0|\otimes\sigma_{G,h,z}$, with the explicit gauge
block defined in Section~\ref{sec:logical_target_stage}. Pure-state
trace distance is $\sqrt{1-F_{0|h,z}}$. Contractivity under the partial
trace proves Eq.~\eqref{eq:bosonic_conditional_decoupling}. This
projection defines a comparison state for the proof and is not an
additional circuit operation. Applying the same argument to a
purification of the probe-averaged output gives its decoupling bound.

\subsubsection{Preservation after averaging and fidelity bound}
Since $a\ell=2\pi$ and $\hat n_B$ has integer spectrum,
$U_{SB}$ commutes with both signal stabilizers. Every $K_z$ and
$C_{h,z}$ also commutes with them. For a bounded spectral function,
\[
 \begin{aligned}
 &\int K_z^\dagger C_{h,z}^\dagger f(U,V)C_{h,z}K_z\,\dd^2z\\
 &\qquad=f(U,V)\int K_z^\dagger K_z\,\dd^2z=f(U,V).
 \end{aligned}
\]
This proves Eq.~\eqref{eq:bosonic_spectral_preservation}. Equivalently,
$\int p_h(z)\mu_{h,z}(s,t)\dd^2z=\mu_h(s,t)$.
It preserves the entire spectral law and hence all fixed-window
tails, not the full gauge density matrix. It preserves squeezing
computed from the averaged state's moments. The average of
conditional moment magnitudes or of conditional decibels is a
different, nonlinear quantity.

For the fidelity bound, consider the simpler feedback that chooses
the closest angular sector centered on $\omega^j$. On $|s|\le a/6$,
$|as|\le\pi/(3d)$, leaving angular margin at least $2\pi/(3d)$
to a decision boundary. Write
$z=\beta e^{\ii(as+2\pi j/d)}+\xi$, where the heterodyne noise has
density $e^{-|\xi|^2}/\pi$. The disk of radius
$\beta\sin[2\pi/(3d)]$ lies inside the correct decision sector.
Its complementary radial probability is $\eta_d(N)$.
The bad position window contributes at most $E_q^{(\pi/3)}(h)$.
Thus the phase-sector rule has error at most their sum, and the
maximum a posteriori rule has no larger error. This proves
Eq.~\eqref{eq:bosonic_average_fidelity} without assuming independence
between the logical and gauge variables. The displayed numerical
operating points follow from the preceding tail certificates, not
from numerical sampling of the continuous readout.

\subsubsection{Weak-readout obstruction on a positive-measure set}
An averaged fidelity bound can conceal outcomes that reveal almost
no logical information. To determine whether this is merely an
isolated readout or a genuine limitation, we bound the posterior
throughout a finite neighborhood of the origin.

\begin{proposition}[Limitation of residue feedback]
\label{prop:bosonic_weak_readout}
Let $P_j(h)=\int_{\mathcal C}w_{h,j}$ and $M_h=\max_jP_j(h)$.
For the finite coherent probe and the feedback class above,
\begin{equation*}
 F_{0|h,z}\le
 \frac{M_he^{4\beta|z|}}{1-M_h+M_he^{4\beta|z|}}.
\end{equation*}
If $M_h<1-\varepsilon$, every outcome in the disk
\begin{equation}
 |z|<\frac1{4\beta}
 \log\frac{(1-\varepsilon)(1-M_h)}{\varepsilon M_h}
 \label{eq:bosonic_weak_disk}
\end{equation}
has logical-zero fidelity below $1-\varepsilon$. This event has
strictly positive probability.
\end{proposition}
\begin{proof}
Write $c_z^2=\pi^{-1}e^{-(|z|^2+N)}$. Uniformly over all residues
and syndromes, $\Lambda_j/c_z^2$ lies between
$e^{-2\beta|z|}$ and $e^{2\beta|z|}$. For any prior event of
probability $P$, its posterior probability is at most
$Pe^{4\beta|z|}/(1-P+Pe^{4\beta|z|})$ by comparing its likelihood
with that of its complement. Apply this to each residue and use
monotonicity in $P$. Solving the upper bound for
$F<1-\varepsilon$ gives the disk. Its radius is positive under
the hypothesis, and Eq.~\eqref{eq:bosonic_positive_density} implies
positive probability. At $z=0$, $F_{0|h,0}=M_h$ exactly.
\end{proof}
Applying this threshold obstruction to a particular preparation
history requires its actual $M_h$. Full rank alone establishes
$M_h<1$, not $M_h<0.99$. An exact witness within the present source
is $d=2$, $h=(0,m/2)$, for any even $m$. After its modular correction,
the position probability density is invariant under
$q\mapsto(m-1)\ell-a-q$: the translated-vacuum sum reflects its
index $n\mapsto m-1-n$, and the modulus of the position filter is
even. This reflection exchanges logical residues zero and one.
Integration over the Zak momentum coordinate is Parseval's
identity, so the residue populations are exactly equal and
$M_h=1/2$. The positive-radius disk in
Eq.~\eqref{eq:bosonic_weak_disk} therefore applies to actual
twelve- and fourteen-call tail-certified outputs.

This is not a no-go theorem for other nonlinear controls, other
probe preparations, or arbitrary bosonic reset channels.

\subsubsection{Conditioning can amplify a modular tail}
Weak logical information is not the only way a refined record can
lose quality. Conditioning may also favor a small region of an
otherwise well-localized syndrome distribution. The next result
shows why preservation of the averaged modular law cannot be
promoted to a tail bound for every probe outcome.

\begin{proposition}[Tail concentration under rare readouts]
\label{prop:bosonic_tail_obstruction}
Let $\nu_h$ be the prior probability measure of
$\theta=as+2\pi j/d$ on the circle. Suppose an angle $\theta_0$
lies in the interior of the bad position window $|s|>a/6$ and
every neighborhood of it has positive prior mass. Then
\begin{equation*}
 E_q(h,Re^{\ii\theta_0})\longrightarrow1\quad(R\longrightarrow\infty).
\end{equation*}
For every threshold below one there is an open, positive-probability
set of finite readouts violating that conditional tail threshold.
\end{proposition}
\begin{proof}
Relative to $\nu_h$, the phase posterior has density
proportional to $e^{2\beta R\cos(\theta-\theta_0)}$.
Choose $0<\delta<\pi$ so that the angular ball $B_\delta(\theta_0)$
lies entirely in the bad interval. On the good set the cosine
is at most $\cos\delta$, whereas the smaller ball
$B_{\delta/2}$ has positive mass and cosine at least
$\cos(\delta/2)$. Hence
\begin{align*}
 1-E_q(h,Re^{\ii\theta_0})
 &\le\frac{\nu_h(\mathrm{good})}{\nu_h(B_{\delta/2})}
 \\
 &\quad\times e^{-2\beta R[\cos(\delta/2)-\cos\delta]}.
\end{align*}
This tends to zero. At sufficiently large finite $R$, continuity
in the readout and strict positivity of $p_h$ give an open set
of violating outcomes with positive probability.
\end{proof}
For the finite-depth vacuum source, a nonzero finite displacement
sum is an analytic position wavefunction and cannot vanish on
an open interval. Thus its modular position prior has support in
the required bad intervals even when their total weight is small.
The proposition applies to that source and to the specified
residue correction. A further continuous syndrome displacement
would define a different instrument requiring new bounds.

\subsubsection{Finite energy for each outcome and mean resource cost}
Put
\begin{equation*}
 B_z=\pi^{-1/2}e^{-(|z|^2+N)/2+\beta|z|}.
\end{equation*}
As a position-space multiplier, $|K_z(q)|\le B_z$ and
$|\partial_q K_z(q)|\le a\beta|z|B_z$. The product rule for
$\hat p=-\ii\partial_q$ gives, including the final residue shift,
\begin{align}
 \sqrt{\langle q^2\rangle^{\rm out}_{h,z}}
 &\le\frac{B_z\sqrt{\langle q^2\rangle_h}}{\sqrt{p_h(z)}}+a(d-1),
 \nonumber\\
 \sqrt{\langle p^2\rangle^{\rm out}_{h,z}}
 &\le\frac{B_z}{\sqrt{p_h(z)}}
       \left[\sqrt{\langle p^2\rangle_h}+a\beta|z|\right].
 \label{eq:bosonic_conditional_energy}
\end{align}
The mixed-state case follows by purification or the corresponding
Hilbert--Schmidt norm. These bounds are finite for every finite
$z$. They depend on $z$ across the unbounded readout plane. The unconditional second moment is also finite because
\begin{align}
 U_{SB}^\dagger\hat p_SU_{SB}&=\hat p_S+a\hat n_B,\nonumber\\
 \langle p^2\rangle_{U}
 &=\langle p^2\rangle_h+2aN\langle p\rangle_h+a^2(N^2+N).
 \label{eq:bosonic_backaction}
\end{align}
Heterodyne averaging and the $q$-displacement feedback do not
change this momentum moment. The feedback shift obeys $0\le r_h(z)\le d-1$.
Since the measurement commutes with $q$, Cauchy--Schwarz bounds the
position cross term's contribution to the mean energy by
$a(d-1)\sqrt{\langle q^2\rangle_h}$. The mean signal energy of the
displayed circuit therefore satisfies
\begin{align}
 \bar n_h^{\rm out}\le{}&\bar n_h+aN\langle p\rangle_h
 +\frac{a^2(N^2+N)}2\nonumber\\
 &+a(d-1)\sqrt{\langle q^2\rangle_h}
 +\frac{a^2(d-1)^2}{2}.
 \label{eq:bosonic_mean_energy}
\end{align}
This is the circuit as drawn, including its mean momentum kick,
without a compensating gate. The probe input additionally uses
$N$ photons. These target-stage resources are separate from the
source energies reported in the tables.

\subsubsection{Numerical fidelity and purity of the corrected outputs}
\label{sec:corrected_logical_methods}
To evaluate the physical circuit efficiently while retaining logical
coherences, first integrate the source fiber over the Zak momentum
coordinate:
\begin{equation*}
 Q_{h,jk}(s)=\int_{-a/2}^{a/2}
 g_{h,j}(s,t)g_{h,k}(s,t)^*\,\dd t.
\end{equation*}
For a fixed readout, the unnormalized logical matrix before the
residue permutation is
\begin{equation*}
 B_{h,jk}(z)=\int_{-a/2}^{a/2}
 \kappa_j(s,z)\kappa_k(s,z)^*Q_{h,jk}(s)\,\dd s.
\end{equation*}
Its trace is $p_h(z)$. Normalization and the permutation selected by
$r_h(z)$ recover Eq.~\eqref{eq:bosonic_logical_matrix}. The common
syndrome phase of the final displacement cancels in that reduced
matrix. Its zero population gives fidelity, and the sum of the
squared matrix-entry magnitudes gives purity.

The source quadrature is split at the modular-window boundaries.
We use $192$ Gauss--Legendre nodes per subinterval and compare with
$384$ at the same selected readouts. The vacuum Zak sum retains
lattice indices from $-12$ to $12$. Independent finite-sum source
probabilities check normalization. Direct two-dimensional evaluation
of the full conditional fiber checks the marginalized matrix
calculation, including its coherences. Trace, positivity, the
pure-target inequality $\mathcal P_{h,z}\ge F_{0|h,z}^2$, and the
convexity check below provide additional consistency tests. The
resulting residuals are retained in the numerical report.

For the distribution plots, sample a pair $(s,j)$ from the normalized
quadrature weights of $Q_{h,jj}(s)$, then draw
\begin{equation*}
 z=\sqrt N e^{\ii(as+2\pi j/d)}+\xi,
 \qquad p(\xi)=\pi^{-1}e^{-|\xi|^2}.
\end{equation*}
This samples the heterodyne Born law represented by the refined
syndrome quadrature. Each sample is followed by the same posterior
feedback rule as the analytical circuit. The supplied script fixes
the random seed and retains all samples. For $M$ independent
readouts, the Dvoretzky--Kiefer--Wolfowitz inequality~\cite{massart1990dkw} gives the
sampling-only band half-width
$\sqrt{\log(2/\alpha)/(2M)}$ at confidence $1-\alpha$ for each
empirical cumulative distribution. This band does not cover
quadrature error or claim simultaneous coverage of all plotted curves.

Finally, the mean conditional purity and the purity after forgetting
$z$ are distinguished explicitly:
\begin{equation*}
 \Tr[(\bar\rho_h^L)^2]
 \le\int p_h(z)\Tr[(\rho^L_{h,z})^2]\,\dd^2z,
\end{equation*}
where $\bar\rho_h^L=\int p_h(z)\rho^L_{h,z}\dd^2z$.
The simulation records both estimates and their conditioning scope.
These calculations characterize representative outputs and do not
supply a uniform guarantee over unobserved source or probe records.

\section*{Data availability}
The source package includes numerical data for the photon statistics,
modular tails, and decoded logical states. Additional data are available
from the corresponding author upon request.

\section*{Code availability}
The source package includes the Python scripts used to verify the squeezing
and modular-tail bounds and to evaluate the conditional logical states.

\section*{Author contributions}
Seid Koudia conceived the study, developed the theoretical framework,
performed the numerical analysis. Selssabil Kadid supported the numerical and theoretical
analyses. L.M.P. guided the analysis of modular-tail
suppression and lattice localization and the discussion of physical implementations. S.C. contributed to the interpretation
of the results and reviewed and edited the manuscript. M.D. supervised the
work and guided the analysis of modular-tail suppression and logical-state
targeting. 

\section*{Competing interests}
The authors declare no competing interests.

\bibliographystyle{IEEEtran}
\bibliography{references}

@article{koudia2026joint,
  title={Joint {GKP} Encoding for {GHZ} States Transmission over Bosonic Quantum {MIMO} Channels},
  author={Koudia, Seid and Kadid, Selssabil and Chatzinotas, Symeon and Debbah, M{\'e}rouane},
  journal={arXiv preprint arXiv:2610.05992},
  year={2026}
}

@article{knill2001linear,
  author  = {Knill, E. and Laflamme, R. and Milburn, G. J.},
  title   = {A scheme for efficient quantum computation with linear optics},
  journal = {Nature},
  volume  = {409},
  pages   = {46--52},
  year    = {2001},
  doi     = {10.1038/35051009}
}

@article{beydler2024sagnac,
  author  = {Beydler, M. M. and Moan, E. R. and Luo, Z. and
             Chu, Z. and Sackett, C. A.},
  title   = {Guided-wave {Sagnac} atom interferometer with large
             area and multiple orbits},
  journal = {AVS Quantum Science},
  volume  = {6},
  number  = {1},
  pages   = {014401},
  year    = {2024},
  doi     = {10.1116/5.0173769}
}

@article{pandey2026sagnac,
  author  = {Pandey, Saurabh and Uzun, Ceren and
             Krzyzanowska, Katarzyna A. and Boshier, Malcolm G.},
  title   = {Multiloop and multiaxis atomtronic {Sagnac} interferometry},
  journal = {Physical Review Research},
  volume  = {8},
  number  = {1},
  pages   = {L012044},
  year    = {2026},
  doi     = {10.1103/xqqg-w58l}
}

@article{procopio2023parameter,
  author={L. M. Procopio},
  title={Parameter estimation via indefinite causal structures},
  journal={Journal of Physics: Conference Series},
  volume={2448},
  number={1},
  pages={012007},
  year={2023},
  doi={10.1088/1742-6596/2448/1/012007}
}

@article{procopio,
  title={Indefinite causal order in cavity quantum electrodynamics},
  author={Casta{\~n}os-Cervantes, Luis Octavio and Procopio, Lorenzo M and Bartley, Tim J},
  journal={Physical Review Research},
  volume={8},
  number={2},
  pages={023295},
  doi={10.1103/wgr6-1g5m},
  year={2026},
  publisher={APS}
}

@article{koudia2025crosstalk,
  title={Crosstalk-resilient quantum {MIMO} for scalable quantum communications},
  author={Koudia, Seid and Chatzinotas, Symeon},
  journal={npj Quantum Information},
  volume={11},
  number={1},
  pages={162},
  year={2025},
  doi={10.1038/s41534-025-01113-x},
  publisher={Nature Publishing Group UK London}
}

@article{koudia2019superposition,
  title={Superposition of causal orders for quantum discrimination of quantum processes},
  author={Koudia, Seid and Gharbi, Abdelhakim},
  journal={International Journal of Quantum Information},
  volume={17},
  number={07},
  pages={1950055},
  year={2019},
  publisher={World Scientific}
}

@article{koudia2023deterministic,
  title={Deterministic generation of multipartite entanglement via causal activation in the quantum internet},
  author={Koudia, Seid and Cacciapuoti, Angela Sara and Caleffi, Marcello},
  journal={IEEE Access},
  volume={11},
  pages={73863--73878},
  year={2023},
  publisher={IEEE}
}

@article{gkp,
  author = {D. Gottesman and A. Kitaev and J. Preskill},
  title = {Encoding a qubit in an oscillator},
  journal = {Phys. Rev. A},
  year = {2001},
  volume = {64},
  pages = {012310},
  doi = {10.1103/PhysRevA.64.012310}
}

@article{switch,
  author = {G. Chiribella and G. M. D'Ariano and P. Perinotti and B. Valiron},
  title = {Quantum computations without definite causal structure},
  journal = {Phys. Rev. A},
  year = {2013},
  volume = {88},
  pages = {022318},
  doi = {10.1103/PhysRevA.88.022318}
}

@article{koudia,
  author = {S. Koudia and A. Gharbi},
  title = {Quantum non-{Gaussianity} from an indefinite causal order of {Gaussian} operations},
  journal = {Int. J. Quantum Inf.},
  year = {2021},
  volume = {19},
  pages = {2150026},
  doi = {10.1142/S021974992150026X}
}

@article{terhal,
  author = {B. M. Terhal and D. Weigand},
  title = {Encoding a qubit into a cavity mode in circuit {QED} using phase estimation},
  journal = {Phys. Rev. A},
  year = {2016},
  volume = {93},
  pages = {012315},
  doi = {10.1103/PhysRevA.93.012315}
}

@article{weigand,
  author = {D. J. Weigand and B. M. Terhal},
  title = {Generating grid states from {Schr\"odinger}-cat states without postselection},
  journal = {Phys. Rev. A},
  year = {2018},
  volume = {97},
  pages = {022341},
  doi = {10.1103/PhysRevA.97.022341}
}

@article{gaussian,
  author = {C. Weedbrook and others},
  title = {{Gaussian} quantum information},
  journal = {Rev. Mod. Phys.},
  year = {2012},
  volume = {84},
  pages = {621--669},
  doi = {10.1103/RevModPhys.84.621}
}

@article{brockqudits,
  author={Brock, Benjamin L. and Singh, Shraddha and Eickbusch, Alec and Sivak, Volodymyr V. and Ding, Andy Z. and Frunzio, Luigi and Girvin, Steven M. and Devoret, Michel H.},
  title={Quantum error correction of qudits beyond break-even},
  journal={Nature}, year={2025}, volume={641}, pages={612--618},
  doi={10.1038/s41586-025-08899-y}
}

@article{sensor,
 author={K. Duivenvoorden and B. M. Terhal and D. Weigand},
 title={Single-mode displacement sensor},
 journal={Phys. Rev. A}, volume={95}, pages={012305}, year={2017},
 doi={10.1103/PhysRevA.95.012305}
}

@article{measurementfree,
 author={J. Hastrup and K. Park and J. B. Brask and R. Filip and U. L. Andersen},
 title={Measurement-free preparation of grid states},
 journal={npj Quantum Inf.},volume={7},pages={17},year={2021},
 doi={10.1038/s41534-020-00353-3}
}

@article{oreshkov2012,
  author = {O. Oreshkov and F. Costa and \v{C}. Brukner},
  title = {Quantum correlations with no causal order},
  journal = {Nat. Commun.},
  year = {2012},
  volume = {3},
  pages = {1092},
  doi = {10.1038/ncomms2076}
}

@article{witness,
  author = {M. Ara\'ujo and C. Branciard and F. Costa and A. Feix and C. Giarmatzi and \v{C}. Brukner},
  title = {Witnessing causal nonseparability},
  journal = {New J. Phys.},
  year = {2015},
  volume = {17},
  pages = {102001},
  doi = {10.1088/1367-2630/17/10/102001}
}

@article{query2014,
  author = {M. Ara\'ujo and F. Costa and \v{C}. Brukner},
  title = {Computational advantage from quantum-controlled ordering of gates},
  journal = {Phys. Rev. Lett.},
  year = {2014},
  volume = {113},
  pages = {250402},
  doi = {10.1103/PhysRevLett.113.250402}
}

@article{communication,
  author = {D. Ebler and S. Salek and G. Chiribella},
  title = {Enhanced communication with the assistance of indefinite causal order},
  journal = {Phys. Rev. Lett.},
  year = {2018},
  volume = {120},
  pages = {120502},
  doi = {10.1103/PhysRevLett.120.120502}
}

@article{procopio2015,
  author = {L. M. Procopio and A. Moqanaki and M. Ara\'ujo and F. Costa and I. A. Calafell and E. G. Dowd and D. R. Hamel and L. A. Rozema and \v{C}. Brukner and P. Walther},
  title = {Experimental superposition of orders of quantum gates},
  journal = {Nat. Commun.},
  year = {2015},
  volume = {6},
  pages = {7913},
  doi = {10.1038/ncomms8913}
}

@article{rubino2017,
  author = {G. Rubino and L. A. Rozema and A. Feix and M. Ara\'ujo and J. M. Zeuner and L. M. Procopio and \v{C}. Brukner and P. Walther},
  title = {Experimental verification of an indefinite causal order},
  journal = {Sci. Adv.},
  year = {2017},
  volume = {3},
  pages = {e1602589},
  doi = {10.1126/sciadv.1602589}
}

@article{richter2026,
  author = {C. M. D. Richter and M. Antesberger and H. Cao and P. Walther and L. A. Rozema},
  title = {Toward an experimental device-independent verification of indefinite causal order},
  journal = {PRX Quantum},
  year = {2026},
  volume = {7},
  pages = {010354},
  doi = {10.1103/5t2y-ddmt}
}

@article{campagne2020,
  author = {P. Campagne-Ibarcq and A. Eickbusch and S. Touzard and E. Zalys-Geller and N. E. Frattini and V. V. Sivak and P. Reinhold and S. Puri and S. Shankar and R. J. Schoelkopf and L. Frunzio and M. Mirrahimi and M. H. Devoret},
  title = {Quantum error correction of a qubit encoded in grid states of an oscillator},
  journal = {Nature},
  year = {2020},
  volume = {584},
  pages = {368--372},
  doi = {10.1038/s41586-020-2603-3}
}

@article{erkilic2026,
  author = {\"O. Erk{\i}l{\i}\c{c} and A. Das and B. Shajilal and P. K. Lam and T. C. Ralph and S. M. Assad},
  title = {A unified optical platform for non-{Gaussian} and fault-tolerant {Gottesman}--{Kitaev}--{Preskill} states},
  journal = {npj Quantum Inf.},
  year = {2026},
  volume = {12},
  pages = {157},
  doi = {10.1038/s41534-026-01336-6}
}

@article{fluhmann2019,
  author = {C. Fl\"uhmann and T. L. Nguyen and M. Marinelli and V. Negnevitsky and K. Mehta and J. P. Home},
  title = {Encoding a qubit in a trapped-ion mechanical oscillator},
  journal = {Nature},
  year = {2019},
  volume = {566},
  pages = {513--517},
  doi = {10.1038/s41586-019-0960-6}
}

@article{larsen2025,
  author = {M. V. Larsen and others},
  title = {Integrated photonic source of {Gottesman}--{Kitaev}--{Preskill} qubits},
  journal = {Nature},
  year = {2025},
  volume = {642},
  pages = {587--591},
  doi = {10.1038/s41586-025-09044-5}
}

@article{yin2023,
  author = {P. Yin and others},
  title = {Experimental super-{Heisenberg} quantum metrology with indefinite gate order},
  journal = {Nat. Phys.},
  year = {2023},
  volume = {19},
  pages = {1122--1127},
  doi = {10.1038/s41567-023-02046-y}
}

@article{shaw2024subsystem,
 author={Shaw, Mackenzie H. and Doherty, Andrew C. and Grimsmo, Arne L.},
 title={Stabilizer Subsystem Decompositions for Single- and Multimode {Gottesman}--{Kitaev}--{Preskill} Codes},
 journal={PRX Quantum}, volume={5}, pages={010331}, year={2024},
 doi={10.1103/PRXQuantum.5.010331}}

@article{pantaleoni2023zak,
 author={Pantaleoni, Giacomo and Baragiola, Ben Q. and Menicucci, Nicolas C.},
 title={{Zak} transform as a framework for quantum computation with the {Gottesman}--{Kitaev}--{Preskill} code},
 journal={Physical Review A}, volume={107}, pages={062611}, year={2023},
 doi={10.1103/PhysRevA.107.062611}}

@article{weigand2020photonpressure,
  author = {Weigand, Daniel J. and Terhal, Barbara M.},
  title = {Realizing modular quadrature measurements via a tunable photon-pressure coupling in circuit {QED}},
  journal = {Physical Review A},
  volume = {101},
  pages = {053840},
  year = {2020},
  doi = {10.1103/PhysRevA.101.053840}
}

@article{massart1990dkw,
  author = {Massart, Pascal},
  title = {The Tight Constant in the {Dvoretzky--Kiefer--Wolfowitz} Inequality},
  journal = {The Annals of Probability},
  volume = {18}, number = {3}, pages = {1269--1283},
  year = {1990}, doi = {10.1214/aop/1176990746}
}

@article{moan2020sagnac,
  author = {E. R. Moan and R. A. Horne and T. Arpornthip and Z. Luo and
            A. J. Fallon and S. J. Berl and C. A. Sackett},
  title = {Quantum rotation sensing with dual {Sagnac} interferometers in an atom-optical waveguide},
  journal = {Phys. Rev. Lett.},
  volume = {124},
  pages = {120403},
  year = {2020},
  doi = {10.1103/PhysRevLett.124.120403}
}
\end{document}